\documentclass[12pt,a4paper]{article}

\usepackage[truedimen,margin=30mm]{geometry} 

\usepackage{amssymb}
\usepackage{amsmath}
\usepackage[hiresbb]{graphicx}
\usepackage{amsthm}   
\usepackage{authblk}   
\usepackage{lscape}   
\usepackage{url}
\usepackage{multirow}
\usepackage{natbib}
\newtheorem{theorem}{Theorem}
\usepackage{ascmac}
\usepackage{fancybox}
\usepackage{graphicx}
\usepackage{subcaption}

\usepackage{booktabs}
\usepackage{threeparttable}

\usepackage{setspace}

\usepackage{times}
\usepackage{microtype}
\usepackage{bbm}
\usepackage{cprotect}
\usepackage{colortbl,xcolor}
\usepackage{lipsum}
\usepackage{soul}
\usepackage[figuresright]{rotating}
\usepackage{dsfont}
\usepackage{here}
\usepackage{titlesec}

\usepackage{color}

\theoremstyle{plain}

\usepackage{xurl}

\makeatletter
\renewcommand{\theequation}{%
\thesection.\arabic{equation}}
\@addtoreset{equation}{section}
\makeatother

\makeatletter
\def\mojiparline#1{
    \newcounter{mpl}
    \setcounter{mpl}{#1}
    \@tempdima=\linewidth
    \advance\@tempdima by-\value{mpl}zw
    \addtocounter{mpl}{-1}
    \divide\@tempdima by \value{mpl}
    \advance\kanjiskip by\@tempdima
    \advance\parindent by\@tempdima
}
\makeatother

\allowdisplaybreaks[4]

\newcommand{\bm}{\boldsymbol}

\title{General Bayesian Inference for Covariate-Adjusted \\ Restricted Mean Survival Time Using Pseudo-Observations}
\author[1]{Ryoma Jibiki \thanks{Address: 6-3-1 Niijuku, Katsushika-ku, Tokyo 125-8585, Japan; Email: ryoma.jibiki.stat@gmail.com}}
\author[2]{Tomohiro Ohigashi}
\author[3]{Shunichiro Orihara}
\author[4]{Kentaro~Sakamaki}
\author[2]{Takashi Sozu}

\affil[1]{Department of Information and Computer Technology, Graduate School of Engineering, Tokyo University of Science, Tokyo, Japan}
\affil[2]{Department of Information and Computer Technology, Faculty of Engineering, Tokyo University of Science, Tokyo, Japan}
\affil[3]{Department of Health Data Science, Tokyo Medical University, Tokyo, Japan}
\affil[4]{Faculty of Health Data Science, Juntendo University, Tokyo, Japan}

\date{}

\begin{document}
\begin{singlespace}
\maketitle
\end{singlespace}
\vspace{-1.5cm}
\begin{center}
{\large\bf Abstract}
\end{center}
The difference in restricted mean survival time (RMST) measures treatment effects without requiring proportional hazards. 
Covariate adjustment can improve estimation precision, but Bayesian generalized method of moments (GMM) based on pseudo-observations can yield excessively conservative credible intervals in small samples. 
We first investigate the asymptotic properties of Bayesian GMM within the general Bayesian inference framework, establishing asymptotic normality of its generalized posterior distribution. 
We show that the resulting point and interval estimates are asymptotically equivalent to their frequentist counterparts obtained using generalized estimating equations (GEE) with the ordinary sandwich variance estimator. 
We then propose a method that normalizes the weighting matrix to unit determinant to remove its parameter-dependent scale component and specifies a corresponding learning rate to preserve these asymptotic properties. 
Simulation results show that the proposed method alleviates the excessive conservatism of Bayesian GMM in small samples while reducing root mean squared error with additional covariate adjustment. 
A heuristic correction to the learning rate further brings coverage probabilities closer to the nominal level, yielding coverage probabilities and average interval widths comparable to those of GEE with a small-sample correction to the sandwich variance estimator. 
In a real-data application with a small sample, the proposed method yields a substantially narrower credible interval than that from Bayesian GMM after covariate adjustment. 
The proposed method provides a basis for developing more complex Bayesian models for covariate-adjusted RMST.



\section{Introduction}
In clinical trials with time-to-event outcomes, the hazard ratio (HR) comparing the treatment and control arms is widely used to summarize treatment effects under the proportional hazards (PH) assumption, which implies that the HR remains constant over time.
When the PH assumption is violated, the HR varies over time, making it difficult to interpret a constant HR as an overall summary of the treatment effects \citep{royston2011use}.
Restricted mean survival time (RMST) has therefore been advocated as an alternative basis for assessing treatment effects, particularly when the PH assumption is questionable \citep{royston2011use,royston2013restricted}.
RMST is defined as the area under the survival curve up to a prespecified time point.
The difference in RMST between the treatment and control arms (dRMST) provides an interpretable measure of treatment effect without requiring the PH assumption.

RMST can be estimated by integrating the Kaplan--Meier estimator or by using parametric and semiparametric survival models \citep{zucker1998restricted, royston2011use, royston2013restricted}.
In randomized clinical trials, covariate adjustment can improve the precision of dRMST estimation and increase statistical power \citep{karrison2018restricted}.
Several frequentist methods have been proposed for estimating RMST with covariate adjustment, including those  based on survival models \citep{karrison1987restricted,zucker1998restricted} and those that directly model RMST \citep{andersen2004regression, tian2014predicting}.
Among the latter, \citet{andersen2004regression} proposed a regression approach for RMST based on a generalized linear model (GLM), with pseudo-observations as the response variable.
The regression coefficients are estimated using generalized estimating equations (GEE).

More recently, \citet{orsini2025bayesian} extended this regression approach using pseudo-observations to a Bayesian framework by applying the Bayesian generalized method of moments (GMM).
Bayesian GMM enables Bayesian inference using a GMM objective function without requiring a fully specified likelihood for the observed data \citep{yin2009bayesian}.
However, Bayesian GMM may yield credible intervals for dRMST with coverage probabilities above the nominal level in small samples,  particularly as the number of covariates increases \citep{orsini2025bayesian}.
\citet{orsini2025bayesian} reported that, in simulations with a sample size of 50, the empirical coverage of 95\% credible intervals increased to 99.1\% after adjustment for two prognostic covariates and reached 100\% when additional non-prognostic covariates were included.
These findings suggest that overly conservative credible intervals may limit the practical gains from covariate adjustment in small samples. 
Such conservatism could also pose a challenge for future extensions to more complex Bayesian models, including those incorporating hierarchical or shrinkage priors, particularly when a larger number of covariates is included.
Furthermore, although the asymptotic properties of the GEE estimator based on pseudo-observations have been established \citep{overgaard2017asymptotic}, the asymptotic properties of the quasi-posterior obtained using Bayesian GMM with pseudo-observations have not been fully investigated.
In particular, it remains unclear whether existing asymptotic theory for GMM-based quasi-posteriors can be directly applied in this setting, as pseudo-observations are generally dependent \citep{chernozhukov2003mcmc, yin2009bayesian, overgaard2017asymptotic}.

In this study, we consider Bayesian GMM within the framework of general Bayesian inference, in which posterior updating is based on a loss function and a learning rate \citep{bissiri2016general}.
We first investigate the asymptotic properties of the associated generalized posterior distribution and clarify its relationship with the corresponding frequentist estimator.
We then propose a generalized Bayesian method that normalizes the weighting matrix in the GMM objective function and specifies the learning rate accordingly, with the aim of alleviating the excessive conservatism
of Bayesian GMM in small samples.
We further introduce a heuristic degrees-of-freedom (df) correction to the learning rate to bring the coverage probabilities of credible intervals for
dRMST closer to the nominal level.

The remainder of this paper is organized as follows.
Section 2 provides the methodological background, including regression analysis using pseudo-observations and the corresponding frequentist and Bayesian GMM approaches.
Section 3 investigates the asymptotic properties of Bayesian GMM based on pseudo-observations and discusses its excessive conservatism in small samples from the perspective of general Bayesian inference.
Section 4 introduces the proposed method, which incorporates normalization of the weighting matrix, a corresponding learning rate, and a heuristic degrees-of-freedom correction to the learning rate.
Section 5 evaluates the finite-sample performance of the proposed methods through simulation studies.
Section 6 illustrates the proposed methods using clinical trial data.
Finally, Section 7 discusses the findings, limitations, and directions for future research.

\section{Preliminaries}
\subsection{Regression model using pseudo-observations}
We consider a randomized controlled trial with \(n\) subjects.
For each subject \(i=1,\ldots,n\), let \(A_i\) denote the treatment indicator, where \(A_i=1\) indicates assignment to the treatment arm and \(A_i=0\) indicates assignment to the control arm, and let \(\bm{X}_i\) denote a \(p\)-dimensional vector of covariates.
Let \(T_i\) and \(C_i\) denote the survival time and censoring time, respectively. 
The observed right-censored survival data are \((\tilde{T}_i,\Delta_i)\), where \(\tilde{T}_i=\min(T_i,C_i)\) and \(\Delta_i=I(T_i\leq C_i)\).
Here, \(\tilde{T}_i\) denotes the observed time, and \(\Delta_i\) denotes the event indicator, with \(\Delta_i=1\) indicating an observed event and \(\Delta_i=0\) indicating censoring.
We assume that \((A_i,\bm{X}_i,T_i,C_i)\), \(i=1,\ldots,n\), are independent and identically distributed.
For regression analysis using pseudo-observations, we further assume that \(C_i\) is independent of \((T_i,A_i,\bm{X}_i)\).
The observed data are denoted by \(\bm{D}=\{(A_i,\bm{X}_i,\tilde{T}_i,\Delta_i)\}_{i=1}^n\).

Let \(Y=\min(T,\tau)\), where \(\tau\) is a prespecified time point.
The RMST at \(\tau\) is defined as
\(\mathrm{RMST}(\tau)=\mathrm{E}[Y]=\int_0^\tau S(t)\,dt\),
where \(S(\cdot)\) is the survival function.
The difference in RMST between the treatment and control arms, referred to as the dRMST, is defined as
\(\mathrm{dRMST}(\tau)
=
\mathrm{E}[Y\mid A=1]
-
\mathrm{E}[Y\mid A=0]
\).
We assume the following generalized linear model for the conditional RMST of subject \(i\), with \(Y_i=\min(T_i,\tau)\):
\begin{equation}
\label{GLM}
\mathrm{E}[Y_i \mid A_i,\bm{X}_i]
=
g^{-1}\left(
\beta_{\mathrm{int}}
+\delta A_i
+\bm{\beta}_{\bm{X}}^\top\bm{X}_i
\right)
=
g^{-1}(\bm{\beta}^\top\bm{Z}_i),
\end{equation}
where \(g(\cdot)\) is a monotone differentiable link function, \(\bm{Z}_i=\{(1,A_i,\bm{X}_i^\top)\}^\top\) with \(q=p+2\), and \(\bm{\beta} =\{(\beta_{\mathrm{int}},\delta,\bm{\beta}_{\bm{X}}^\top)\}^\top \in\Theta\), with \(\Theta\subseteq\mathbb{R}^q\) denoting the parameter space.
Hereafter, we consider the identity link model, so that
\(\mathrm{E}[Y_i\mid A_i,\bm{X}_i]
=
\bm{\beta}^\top\bm{Z}_i\).
Under the identity link,  $\mathrm{dRMST}(\tau) = \delta$.

Because \(Y_i\) may not be observed due to censoring, it is replaced by the pseudo-observation \(\hat{\theta}_{n,i}\) in \eqref{GLM} \citep{andersen2004regression}.
The mean model is then specified as
\(
\mbox{\(\mathrm{E}[\hat{\theta}_{n,i}\mid A_i,\bm{X}_i]\)}
=
\bm{\beta}^\top\bm{Z}_i
\).
Here, \(\hat{\theta}_{n,i}\) is defined as
\(
\hat{\theta}_{n,i}
=
n\int_0^\tau \hat{S}(t)\,dt
-
(n-1)\int_0^\tau \hat{S}^{-i}(t)\,dt
\),
where \(\hat{S}(t)\) denotes the Kaplan--Meier estimator and \(\hat{S}^{-i}(t)\) denotes the corresponding leave-one-out estimator obtained by excluding subject \(i\).

\subsection{Frequentist estimation}
\label{sec:frequentist_po}
In the frequentist approach, \(\bm{\beta}\) is estimated by solving a generalized estimating equation based on the pseudo-observations:
\begin{equation}
\label{score_eq}
U_n(\bm{\beta})
=
\frac{1}{n}
\sum_{i=1}^n
\bm{Z}_i
\left\{
\hat{\theta}_{n,i}
-
\bm{\beta}^\top\bm{Z}_i
\right\}
=
\bm{0}.
\end{equation}
We assume that \(\sum_{i=1}^n\bm{Z}_i\bm{Z}_i^\top\) is nonsingular, ensuring the existence of a unique solution \(\hat{\bm{\beta}}\) to \eqref{score_eq}, and that \(\hat{\bm{\beta}}\in\Theta\).
Under appropriate regularity conditions, \(\hat{\bm{\beta}}\) is consistent and asymptotically normal:
\(
\sqrt{n}(\hat{\bm{\beta}}-\bm{\beta}_0)
\overset{d}{\to}
\mathcal{N}(
\bm{0},
\{\mathrm{E}[\bm{Z}\bm{Z}^\top]\}^{-1}
\Sigma
\{\mathrm{E}[\bm{Z}\bm{Z}^\top]\}^{-1}
)
\),
where \(\bm{\beta}_0\) denotes the true parameter value and
\(\Sigma\) denotes the asymptotic covariance matrix of
\(\sqrt{n}U_n(\bm{\beta}_0)\) \citep{overgaard2017asymptotic}.
A commonly used estimator of \(\Sigma\) is the Huber--White estimator
\(
\hat{\Sigma}_n^{\mathrm{HW}}
=
(1/n)\sum_{i=1}^n
\bm{Z}_i\bm{Z}_i^\top
(
\hat{\theta}_{n,i}
-
\hat{\bm{\beta}}^\top\bm{Z}_i
)^2
\).
The corresponding ordinary sandwich variance estimator of \(\sqrt{n}(\hat{\bm{\beta}}-\bm{\beta}_0)\) is
\begin{equation}
\label{ordinary_sandwich_estimator}
\left\{
\frac{1}{n}\sum_{i=1}^n
\bm{Z}_i\bm{Z}_i^\top
\right\}^{-1}
\hat{\Sigma}_n^{\mathrm{HW}}
\left\{
\frac{1}{n}\sum_{i=1}^n
\bm{Z}_i\bm{Z}_i^\top
\right\}^{-1}.
\end{equation}
Under appropriate regularity conditions, \(\hat{\Sigma}_n^{\mathrm{HW}}\overset{p}{\to}\widetilde{\Sigma}\), where \(\widetilde{\Sigma}\) does not generally coincide with \(\Sigma\)
\citep{overgaard2017asymptotic, mack2025inference}. 
Consequently, the ordinary sandwich variance estimator is, in general, not a consistent estimator of the asymptotic covariance matrix of \(\sqrt{n}(\hat{\bm{\beta}}-\bm{\beta}_0)\).

\subsection{Bayesian estimation based on Bayesian GMM}
\label{sec:extension_bayes}
\citet{orsini2025bayesian} extended the frequentist method using pseudo-observations described in Section~\ref{sec:frequentist_po} to a Bayesian framework by applying Bayesian GMM, originally proposed by \citet{yin2009bayesian}. 
Bayesian GMM constructs a pseudo-likelihood function based on the GMM objective function.
In the present setting, the population moment condition is given by
\(
U(\bm{\beta})
=
\mathrm{E}[
\bm{Z}_i
\{
Y_i-\bm{\beta}^\top\bm{Z}_i
\}
]
=
\bm{0}
\).
The corresponding sample moment condition, \(U_n(\bm{\beta})=\bm{0}\), is given by equation~\eqref{score_eq}.
The GMM estimator is obtained by minimizing the following objective function over \(\Theta\):
\(
Q_n(\bm{\beta})
=
nU_n(\bm{\beta})^\top
W_n(\bm{\beta})
U_n(\bm{\beta})
\),
where \(W_n(\bm{\beta})\) is a positive definite weighting matrix for all \(\bm{\beta}\in\Theta\). 
In Bayesian GMM, the weighting matrix is specified as
\begin{equation}
\label{gmm_weighting_matrix}
W_n(\bm{\beta})
=
\Sigma_n^{-1}(\bm{\beta}),
\qquad
\Sigma_n(\bm{\beta})
=
\frac{1}{n}\sum_{i=1}^n
\bm{Z}_i\bm{Z}_i^\top
\left(
\hat{\theta}_{n,i}-\bm{\beta}^\top\bm{Z}_i
\right)^2
-
U_n(\bm{\beta})U_n(\bm{\beta})^\top.
\end{equation}
We assume that \(\Sigma_n(\bm{\beta})\) is positive definite for all \(\bm{\beta}\in\Theta\).

The pseudo-likelihood construction in Bayesian GMM is motivated by the asymptotic properties of the GMM objective function at the true parameter value \(\bm{\beta}_0\) under the assumption of independence across subjects.
In the present setting, this assumption holds for the original outcomes \(Y_i\) in equation~\eqref{GLM}.
Let \(U_n^{\mathrm{orig}}(\bm{\beta})\), \(\Sigma_n^{\mathrm{orig}}(\bm{\beta})\), and \(Q_n^{\mathrm{orig}}(\bm{\beta})\) denote \(U_n(\bm{\beta})\), \(\Sigma_n(\bm{\beta})\), and \(Q_n(\bm{\beta})\), respectively, constructed using the original outcomes \(Y_i\) in place of pseudo-observations \(\hat{\theta}_{n,i}\).
Under appropriate regularity conditions, the law of large numbers and the central limit theorem imply that \(\Sigma_n^{\mathrm{orig}}(\bm{\beta}_0) \xrightarrow{p}\Sigma^{\mathrm{orig}}\) and \(\sqrt{n}U_n^{\mathrm{orig}}(\bm{\beta}_0) \xrightarrow{d}\mathcal{N}(\bm{0},\Sigma^{\mathrm{orig}})\), and hence
\begin{equation}
\label{Qn_d_chi}
Q_n^{\mathrm{orig}}(\bm{\beta}_0)
\overset{d}{\to}\chi_q^2,
\end{equation}
where \(\Sigma^{\mathrm{orig}}\) denotes the asymptotic covariance matrix of \(\sqrt{n}U_n^{\mathrm{orig}}(\bm{\beta}_0)\).
Motivated by this asymptotic property, \citet{yin2009bayesian} constructed the pseudo-likelihood function, which can be expressed in the present notation as
\(
\tilde L^{\mathrm{orig}}(\bm{\beta})
\propto
\exp\{-Q_n^{\mathrm{orig}}(\bm{\beta})/2\}
\).
\citet{orsini2025bayesian} applied this pseudo-likelihood construction to the setting in which pseudo-observations are used as outcomes, yielding
\begin{equation}
\label{gmm_pseudo_likelihood}
\tilde{L}(\bm{\beta}\mid\bm{D})
\propto
\exp\left\{-\frac{1}{2}Q_n(\bm{\beta})\right\}
=
\exp\left\{
-\frac{n}{2}
U_n(\bm{\beta})^\top
W_n(\bm{\beta})
U_n(\bm{\beta})
\right\}.
\end{equation}
They obtained the posterior distribution by updating the prior distribution for \(\bm{\beta}\) using \(\tilde{L}(\bm{\beta}\mid\bm{D})\).
However, the independence assumption generally fails because each pseudo-observation is constructed using information from the entire sample.
As shown by \citet{overgaard2017asymptotic}, although \(\sqrt{n}U_n(\bm{\beta}_0)\) is asymptotically normal under appropriate regularity conditions, \(\Sigma_n(\bm{\beta}_0)\) does not generally converge to its asymptotic covariance matrix \(\Sigma\).
Therefore,  unlike \(Q_n^{\mathrm{orig}}(\bm{\beta}_0)\), \(Q_n(\bm{\beta}_0)\) does not generally have the asymptotic chi-squared distribution in \eqref{Qn_d_chi}, and the pseudo-likelihood construction above cannot be directly justified by the asymptotic argument used in Bayesian GMM.

In this study, we instead interpret Bayesian GMM within the framework of general Bayesian inference, with \(Q_n(\bm{\beta})\) serving as the loss function.
This interpretation does not require \(Q_n(\bm{\beta}_0)\) to have an asymptotic chi-squared distribution.
The general Bayesian framework is described in Section 3.1.

\section{General Bayesian perspective on Bayesian GMM}
\subsection{Asymptotic properties of Bayesian GMM}
General Bayesian inference extends Bayesian inference by allowing posterior updating to be based on a general loss function rather than being restricted to a likelihood function \citep{bissiri2016general}.
Let \(J(\bm{D},\bm{\beta})\) denote a loss function for the parameter \(\bm{\beta}\) based on the observed data \(\bm{D}\).
The generalized posterior distribution \(\pi(\bm{\beta} \mid \bm{D})\) is given by
\(
\pi(\bm{\beta}\mid\bm{D})
\propto
\exp\left\{-\eta J(\bm{D},\bm{\beta})\right\}
\pi(\bm{\beta})
\),
where \(\pi(\bm{\beta})\) denotes the prior distribution and \(\eta>0\) is the learning rate that controls the overall scale of the loss function.
In this study, we allow \(\eta\) to depend on the observed data \(\bm{D}\), but not on the parameter \(\bm{\beta}\).

When \(Q_n(\bm{\beta})\) is used as the loss
function, the generalized posterior distribution becomes
\(
\pi(\bm{\beta}\mid\bm{D})
\propto
\exp\left\{-\eta Q_n(\bm{\beta})\right\}
\pi(\bm{\beta})
=
\exp\left\{
-\eta n
U_n(\bm{\beta})^\top
W_n(\bm{\beta})
U_n(\bm{\beta})
\right\}
\pi(\bm{\beta})
\).
The pseudo-likelihood function in \eqref{gmm_pseudo_likelihood} shows that Bayesian GMM corresponds to general Bayesian inference with loss function \(Q_n(\bm{\beta})\) and learning rate \(\eta = 1/2\).
Building on the asymptotic theory of \citet{chernozhukov2003mcmc}, the following theorem establishes the asymptotic distribution of the generalized posterior distribution based on pseudo-observations.
\begin{theorem}
\label{thm:asymptotic}
Let \(W_n^\dagger(\bm{\beta})\) be an arbitrary weighting matrix satisfying appropriate regularity conditions, 
and suppose that the loss function is
\(J(\bm{D},\bm{\beta})
=
nU_n(\bm{\beta})^\top
W_n^\dagger(\bm{\beta})
U_n(\bm{\beta})\).
Then, under additional regularity conditions, the generalized posterior distribution of \(\bm{h}=\sqrt{n}(\bm{\beta}-\hat{\bm{\beta}})\) converges in probability to
\[
\mathcal{N}\left(
\bm{0},
\frac{1}{2\eta_0}
\{\mathrm{E}[\bm{Z}\bm{Z}^\top]\}^{-1}
(W^\dagger)^{-1}
\{\mathrm{E}[\bm{Z}\bm{Z}^\top]\}^{-1}
\right),
\]
where \(\hat{\bm{\beta}}\) is the solution to equation~\eqref{score_eq}, and \(W^\dagger\) and \(\eta_0\) denote the probability limits of \(W_n^\dagger(\bm{\beta}_0)\) and \(\eta\), respectively, with \(W^\dagger\) being positive definite and \(\eta_0 >0 \).
This convergence holds in the total variation of moments norm defined by \citet{chernozhukov2003mcmc} for any finite moment order.
\end{theorem}

\noindent
The regularity conditions and proof of Theorem~\ref{thm:asymptotic} are provided in the Supplementary Material.
Under the regularity conditions of Theorem~\ref{thm:asymptotic}, if \(W_n^\dagger(\bm{\beta})\) and \(\eta\) are chosen such that
\begin{equation}
\label{condtion_W_eta}
\frac{(W^\dagger)^{-1}}{2\eta_0}
=
\widetilde{\Sigma},
\end{equation}
the generalized posterior distribution of \(\bm{h}\) is asymptotically normal with mean \(\bm{0}\) and covariance matrix
\(
\{\mathrm{E}[\bm{Z}\bm{Z}^\top]\}^{-1}
\widetilde{\Sigma}
\{\mathrm{E}[\bm{Z}\bm{Z}^\top]\}^{-1}
\),
which is the probability limit of the ordinary sandwich variance estimator in \eqref{ordinary_sandwich_estimator}.
Convergence in the total variation of moments norm further implies that all finite-order posterior moments of \(\bm{h}\), including its mean and covariance matrix, converge in probability to their counterparts under the limiting normal distribution.
Consequently, for each regression coefficient, the posterior mean and equal-tailed credible interval are asymptotically equivalent to the corresponding frequentist point estimate and Wald confidence interval based on \(\hat{\bm{\beta}}\) and the ordinary sandwich variance estimator.

For Bayesian GMM, under the sufficient conditions given in the Supplementary Material, the weighting matrix \(W_n(\bm{\beta})\) defined in  \eqref{gmm_weighting_matrix} satisfies the regularity conditions imposed on \(W_n^\dagger(\bm{\beta})\) in Theorem~\ref{thm:asymptotic}.
Furthermore, \(W_n(\bm{\beta})\) and \(\eta=1/2\) together satisfy \eqref{condtion_W_eta}.
Thus, the choice \(\eta=1/2\) in Bayesian GMM can be interpreted as a calibration that yields asymptotic agreement with frequentist inference based on the ordinary sandwich variance estimator.

\subsection{Small-sample conservatism of Bayesian GMM}
In their simulation study, \citet{orsini2025bayesian} reported that the coverage probabilities of credible intervals obtained using Bayesian GMM tend to exceed the nominal level by a greater margin as the number of covariates increases in small samples.
We examine this excessive conservatism from the perspective of general Bayesian inference, focusing on the role of the weighting matrix.

In general Bayesian inference, the learning rate \(\eta\) uniformly controls the influence of the loss function on the generalized posterior distribution because it does not depend on \(\bm{\beta}\).
In Bayesian GMM, the weighting matrix \(W_n(\bm{\beta})\) also affects the scale of the loss function \(Q_n(\bm{\beta})\). 
Unlike the learning rate, however, \(W_n(\bm{\beta})\) varies with \(\bm{\beta}\), so its influence on the scale of \(Q_n(\bm{\beta})\) depends on the parameter value.
This parameter-dependent variation may contribute to the excessive conservatism of Bayesian GMM in small samples. 
Specifically, variations in \(W_n(\bm{\beta})\) may prevent the quadratic form \(U_n(\bm{\beta})^\top W_n(\bm{\beta})U_n(\bm{\beta})\) from increasing sufficiently as \(\bm{\beta}\) moves away from \(\hat{\bm{\beta}}\), which minimizes this quadratic form.
To examine how an insufficient increase in the quadratic form affects the pseudo-likelihood function in \eqref{gmm_pseudo_likelihood}, we consider the following pseudo-likelihood ratio:
\(
\tilde L(\bm{\beta}\mid\bm{D})
/
\tilde L(\hat{\bm{\beta}}\mid\bm{D})
=
\exp\{
-(n/2)
U_n(\bm{\beta})^\top
W_n(\bm{\beta})
U_n(\bm{\beta})
\}
\).
This expression shows that, for a given value of the quadratic form, the relative decrease in the pseudo-likelihood is less pronounced when the sample size \(n\) is smaller. 
Consequently, in small samples, an insufficient increase in the quadratic form due to variations in \(W_n(\bm{\beta})\) may result in a relatively slow decay of the pseudo-likelihood, potentially allowing substantial posterior mass to remain in regions far from \(\hat{\bm{\beta}}\) and leading to overly wide credible intervals.

In contrast, in large samples, the influence of the parameter-dependent variation in \(W_n(\bm{\beta})\) on the scale of the loss function is expected to diminish.
Indeed, under the regularity conditions of Theorem~\ref{thm:asymptotic}, the generalized posterior distribution of \(\bm{\beta}\) concentrates around \(\hat{\bm{\beta}}\), and \(W_n(\bm{\beta})\) becomes approximately constant within the region where the generalized posterior distribution concentrates.

\section{Proposed method}
\subsection{Normalization of the weighting matrix}
\label{subsec:normalize_weight}
As discussed in the previous section, the parameter-dependent weighting matrix \(W_n(\bm{\beta})\) may contribute to the excessive conservatism of Bayesian GMM in small samples. 
Because the learning rate \(\eta\) uniformly controls the influence of the loss function on the generalized posterior distribution, it cannot separately account for variations in the scale of \(Q_n(\bm{\beta})\) induced by \(W_n(\bm{\beta})\). 
To address this issue, we propose separating and removing the component of \(W_n(\bm{\beta})\) that influences the overall scale of \(Q_n(\bm{\beta})\), thereby distinguishing the roles of the weighting matrix and the learning rate in scale adjustment. 
We then specify a learning rate corresponding to the resulting weighting matrix, with the aim of alleviating the excessive conservatism of Bayesian GMM in small samples.

To separate the component of \(W_n(\bm{\beta})\) that influences the overall  scale of \(Q_n(\bm{\beta})\), we first consider its eigendecomposition.
Let \(\lambda_j(\bm{\beta})\), \(j=1,\ldots,q\), denote the eigenvalues of \(W_n(\bm{\beta})\), and let \(\bm{v}_j(\bm{\beta})\) denote the corresponding orthonormal eigenvectors.
Then,
\(
W_n(\bm{\beta})
=
V(\bm{\beta})\Lambda(\bm{\beta})V(\bm{\beta})^\top
\),
where
\(
\Lambda(\bm{\beta})
=
\operatorname{diag}\{
\lambda_1(\bm{\beta}),\ldots,\lambda_q(\bm{\beta})
\}
\)
and
\(
V(\bm{\beta})
=
[
\bm{v}_1(\bm{\beta}),\ldots,\bm{v}_q(\bm{\beta})
]
\).
Using the eigendecomposition, \(Q_n(\bm{\beta})\) can be expressed as
\(
Q_n(\bm{\beta})
=
n\sum_{j=1}^{q}
\lambda_j(\bm{\beta})
\{z_j(\bm{\beta})\}^2
\),
where \(z_j(\bm{\beta}) = \bm{v}_j(\bm{\beta})^\top U_n(\bm{\beta})\) for \(j=1,\ldots,q\).
Thus, \(z_j(\bm{\beta})\) represents the component of \(U_n(\bm{\beta})\) in the direction of \(\bm{v}_j(\bm{\beta})\), and \(Q_n(\bm{\beta})/n\) can be viewed as a weighted sum of \(\{z_j(\bm{\beta})\}^2\), with \(\lambda_j(\bm{\beta})\) serving as the corresponding weights.
Since these weights \(\lambda_j(\bm{\beta})\) affect the scale of \(Q_n(\bm{\beta})\), we express each weight as the product of a common scale component and a rescaled weight:
\(
\lambda_j(\bm{\beta})
=
c_n(\bm{\beta})\tilde{\lambda}_j(\bm{\beta})
\)
for \(j=1,\ldots,q\),
where \(c_n(\bm{\beta})>0\) represents the overall scale of the weights and \(\tilde{\lambda}_j(\bm{\beta})\) represents the corresponding rescaled weight.
Defining
\(
\widetilde{\Lambda}(\bm{\beta})
=
\operatorname{diag}\{
\tilde{\lambda}_1(\bm{\beta}),\ldots,
\tilde{\lambda}_q(\bm{\beta})
\}\), we have
\(\Lambda(\bm{\beta})
=
c_n(\bm{\beta})\widetilde{\Lambda}(\bm{\beta})\), and hence
\(
W_n(\bm{\beta})
=
c_n(\bm{\beta})
V(\bm{\beta})
\widetilde{\Lambda}(\bm{\beta})
V(\bm{\beta})^\top
\).
We define
\(
W_n^*(\bm{\beta})
=
V(\bm{\beta})
\widetilde{\Lambda}(\bm{\beta})
V(\bm{\beta})^\top
\),
so that
\(W_n(\bm{\beta})
=
c_n(\bm{\beta})W_n^*(\bm{\beta})\).
Accordingly, \(Q_n(\bm{\beta})\) can be expressed as
\(
Q_n(\bm{\beta})
=
c_n(\bm{\beta})Q_n^*(\bm{\beta})
\),
where
\begin{equation}
\label{normalized_loss_function}
Q_n^*(\bm{\beta})
=
nU_n(\bm{\beta})^\top
W_n^*(\bm{\beta})
U_n(\bm{\beta}).
\end{equation}
Thus, \(c_n(\bm{\beta})\) can be interpreted as the component that controls the overall scale of \(Q_n(\bm{\beta})\), and \(Q_n^*(\bm{\beta})\) is obtained by removing this component. The weighting matrix \(W_n^*(\bm{\beta})\) preserves the relative magnitudes of the weights and the eigenvector directions.
However, this decomposition does not uniquely determine \(c_n(\bm{\beta})\) and \(W_n^*(\bm{\beta})\). We therefore impose a normalization constraint on \(\tilde{\lambda}_j(\bm{\beta})\) for \(j=1,\ldots,q\) to uniquely determine both.

This normalization constraint is intended to reduce the influence of \(W_n^*(\bm{\beta})\) on the scale of the generalized posterior distribution. 
However, because the generalized posterior distribution is not available in closed form in finite samples, we first consider a normalization constraint based on the asymptotic distribution established in Theorem~\ref{thm:asymptotic}.
The generalized posterior distribution is multivariate, while the learning rate \(\eta\) is a scalar that uniformly controls the influence of the loss function on the generalized posterior distribution. Accordingly, we use the generalized variance, defined as the determinant of the covariance matrix, as a scalar measure of the overall scale of the asymptotic generalized posterior distribution.
By Theorem~\ref{thm:asymptotic}, the generalized variance of the asymptotic generalized posterior distribution of \(\bm{h}\)
is given by
\begin{equation}
\label{asymptotic_generalized_variance}
\begin{aligned}
&\det\left[
\frac{1}{2\eta_0}
\left\{\mathrm{E}[\bm{Z}\bm{Z}^\top]\right\}^{-1}
(W^*)^{-1}
\left\{\mathrm{E}[\bm{Z}\bm{Z}^\top]\right\}^{-1}
\right] \\
&\qquad =
\frac{1}{(2\eta_0)^q\det(W^*)}
\det\left[
\left\{\mathrm{E}[\bm{Z}\bm{Z}^\top]\right\}^{-1}
\left\{\mathrm{E}[\bm{Z}\bm{Z}^\top]\right\}^{-1}
\right],
\end{aligned}
\end{equation}
where \(W^*\) denotes the probability limit of \(W_n^*(\bm{\beta}_0)\).
Equation~\eqref{asymptotic_generalized_variance} shows that \(W^*\) affects the generalized variance of the asymptotic generalized posterior distribution through its determinant. 
Therefore, to eliminate the influence of \(W^*\) on the generalized variance of the asymptotic generalized posterior distribution, we consider the following normalization constraint:
\(\det(W^*)=1\).
However, the constraint applies to the probability limit of \(W_n^*(\bm{\beta})\) evaluated at the true parameter value \(\bm{\beta}_0\) and does not directly constrain the influence of \(W_n^*(\bm{\beta})\) on the scale of the generalized posterior distribution in finite samples. 
In finite samples, the generalized posterior distribution depends on \(W_n^*(\bm{\beta})\) evaluated at each parameter value \(\bm{\beta}\). 
We therefore extend the normalization constraint to all \(\bm{\beta}\in\Theta\), with the aim of mitigating the influence of \(\bm{\beta}\)-dependent variations in \(W_n^*(\bm{\beta})\) on the scale of the generalized posterior distribution. 
Specifically, we impose the following constraint, which fixes the determinant of \(W_n^*(\bm{\beta})\) at one for all \(\bm{\beta}\in\Theta\):
\begin{equation}
\label{normalization_constraint}
\det\left\{W_n^*(\bm{\beta})\right\}=1,
\qquad
\bm{\beta}\in\Theta.
\end{equation}
Equivalently,
\(
\prod_{j=1}^{q}\tilde{\lambda}_j(\bm{\beta})=1
\)
for \(\bm{\beta}\in\Theta\).

Under the normalization constraint in \eqref{normalization_constraint}, \(c_n(\bm{\beta})\) is uniquely determined as
\(
c_n(\bm{\beta})
=
[
\det\{W_n(\bm{\beta})\}
]^{1/q}
=
\{
\prod_{j=1}^{q}\lambda_j(\bm{\beta})
\}^{1/q}
\),
which is the geometric mean of the eigenvalues of \(W_n(\bm{\beta})\) and represents the overall scale of the weights.
The normalized weighting matrix is therefore given by
\begin{equation}
\label{normalized_weighting_matrix}
W_n^*(\bm{\beta})
=
\frac{W_n(\bm{\beta})}{c_n(\bm{\beta})}
=
\frac{W_n(\bm{\beta})}
{\left[\det\left\{W_n(\bm{\beta})\right\}\right]^{1/q}}.
\end{equation}
Since \(c_n(\bm{\beta})>0\), \(W_n^*(\bm{\beta})\) is also positive definite for all \(\bm{\beta}\in\Theta\).
The corresponding loss function \(Q_n^*(\bm{\beta})\) is given in \eqref{normalized_loss_function}.
An important property of this normalization is that it preserves the minimizer of the loss function in finite samples. 
Since \(W_n(\bm{\beta})\) and \(W_n^*(\bm{\beta})\) are positive definite,
\(
Q_n(\bm{\beta})=0
\Longleftrightarrow
Q_n^*(\bm{\beta})=0
\Longleftrightarrow
U_n(\bm{\beta})=\bm{0}
\).
Therefore,
\(
\operatorname{arg\,min}_{\bm{\beta}\in\Theta}Q_n(\bm{\beta})
=
\operatorname{arg\,min}_{\bm{\beta}\in\Theta}Q_n^*(\bm{\beta})
=
\hat{\bm{\beta}}
\).

We next determine the learning rate \(\eta^*\) associated with \(Q_n^*(\bm{\beta})\) so that the resulting generalized posterior distribution has the same asymptotic distribution as that of Bayesian GMM.
Under the sufficient conditions given in the Supplementary Material, the normalized weighting matrix \(W_n^*(\bm{\beta})\) satisfies the regularity conditions imposed on \(W_n^\dagger(\bm{\beta})\) in Theorem~\ref{thm:asymptotic}.
Provided that the remaining regularity conditions of Theorem~\ref{thm:asymptotic} are satisfied,
the asymptotic covariance matrix of 
\(\bm{h}\)
under the proposed generalized posterior distribution coincides with that under Bayesian GMM if
\(
\{1/(2\eta_0^*)\}(W^*)^{-1}=W^{-1}
\),
where \(\eta_0^*\) denotes the probability limit of \(\eta^*\), and \(W\) denotes the probability limit of \(W_n(\bm{\beta}_0)\).
Taking probability limits in \eqref{normalized_weighting_matrix} at \(\bm{\beta}=\bm{\beta}_0\) gives \(W=\{\det(W)\}^{1/q}W^*\).
Substituting this relationship into the above condition yields
\(
\eta_0^*
=
\{\det(W)\}^{1/q}/2
\).
Accordingly, using \(c_n(\hat{\bm{\beta}})\) as a consistent estimator of \(\{\det(W)\}^{1/q}\), we specify the proposed learning rate as
\begin{equation}
\label{eta_propose1}
\eta^*
=
\frac{c_n(\hat{\bm{\beta}})}{2}
=
\frac{
\left[\det\left\{W_n(\hat{\bm{\beta}})\right\}\right]^{1/q}
}{2}.
\end{equation}
Consequently,
\(
\eta^*
\xrightarrow{p}
\eta_0^*
=
\{\det(W)\}^{1/q}/2
\).
Using the normalized weighting matrix \(W_n^*(\bm{\beta})\) in \eqref{normalized_weighting_matrix} and the learning rate \(\eta^*\) in \eqref{eta_propose1}, we define the proposed generalized posterior distribution as
\begin{equation}
\label{proposed_generalized_posterior}
\begin{aligned}
\pi(\bm{\beta}\mid\bm{D})
\propto
\exp\left\{-\eta^* Q_n^*(\bm{\beta})\right\}
\pi(\bm{\beta}) 
=
\exp\left\{
-\eta^* n
U_n(\bm{\beta})^\top
W_n^*(\bm{\beta})
U_n(\bm{\beta})
\right\}
\pi(\bm{\beta}).
\end{aligned}
\end{equation}

While the learning rate \(\eta^*\) ensures that the proposed generalized posterior distribution has the same asymptotic distribution as that of Bayesian GMM, the normalization of the weighting matrix is expected to alleviate the excessive conservatism of Bayesian GMM in small samples.
However, this normalization alone does not necessarily ensure that credible interval coverage probabilities are close to the nominal level in small samples. 
In frequentist inference, small-sample corrections, such as that used in the HC3 estimator, are employed to bring the coverage probabilities of confidence intervals closer to the nominal level.
Although the HC3 estimator does not explicitly account for the dependence among pseudo-observations, it is used by default instead of the Huber--White estimator in the R package \texttt{eventglm} for regression using pseudo-observations \citep{sachs2022event,mack2025inference}.
With the same aim for credible intervals, we introduce a df correction to \(\eta^*\) in the following subsection and propose a df-corrected learning rate \(\eta_{\mathrm{df}}^*\).

\subsection{df correction}
We consider a df correction motivated by the higher-order asymptotic properties of the GMM objective function.
As described in Section~\ref{sec:extension_bayes}, the pseudo-likelihood construction in Bayesian GMM is motivated by the asymptotic chi-squared distribution of \(Q_n^{\mathrm{orig}}(\bm{\beta}_0)\) in \eqref{Qn_d_chi}.
\citet{bun2020finite} investigated the finite-sample distribution of the centered GMM Anderson--Rubin statistic, which corresponds to \(Q_n^{\mathrm{orig}}(\bm{\beta}_0)\) in our notation.
Under the regularity conditions of their Proposition 2, they showed that the df-corrected statistic
\(
Q_{n,\mathrm{df}}^{\mathrm{orig}}(\bm{\beta}_0)
=
\{(n-q-2)/n\}Q_n^{\mathrm{orig}}(\bm{\beta}_0)
\)
satisfies
\(
P{\{Q_{n,\mathrm{df}}^{\mathrm{orig}}
(\bm{\beta}_0)\le x\}}
=
F_{\chi_q^2}(x)+o(n^{-1})
\),
where \(F_{\chi_q^2}\) denotes the cumulative distribution function of the chi-squared distribution with \(q\) degrees of freedom.
Thus, the correction improves the higher-order accuracy of the chi-squared approximation that motivates the pseudo-likelihood construction in Bayesian GMM.

Motivated by this result, we incorporate the df correction into the proposed generalized posterior distribution in \eqref{proposed_generalized_posterior} by replacing \(\eta^*\) with 
\begin{equation}
\label{eta_propose2}
\eta_{\mathrm{df}}^*
=
\frac{n-q-2}{n}\eta^*
=
\frac{n-q-2}{n}
\frac{
\left[\det\left\{W_n(\hat{\bm{\beta}})\right\}\right]^{1/q}
}{2},
\end{equation}
for \(n>q+2\).
The higher-order result of \citet{bun2020finite} does not directly apply to the present setting because the independence and symmetry assumptions on the moment vectors in their Proposition 2 are not generally satisfied.
Therefore, we incorporate the df correction heuristically and evaluate its finite-sample performance through simulation studies.
Since \((n-q-2)/n \to 1\) for fixed \(q\), \(\eta_{\mathrm{df}}^*\) has the same probability limit as \(\eta^*\). 
Thus, the df correction does not alter the asymptotic distribution of the generalized posterior distribution established in Theorem~\ref{thm:asymptotic}.
Hereafter, we refer to the proposed methods using the learning rates in \eqref{eta_propose1} and \eqref{eta_propose2} as the uncorrected and df-corrected proposed methods, respectively.
\section{Simulation study}
\subsection{Simulation settings}
We conducted simulation studies to evaluate the finite-sample performance of the proposed methods.
The total sample size was set to \(n \in \{30, 50, 70, 100, 150\}\), with equal allocation to the treatment (\(A_i=1\)) and control (\(A_i=0\)) arms.
For subject \(i\), the survival time \(T_i\) was generated from a Weibull distribution conditional on covariates with the following hazard function:
\[
h_i(t)
=
\frac{a_{A_i}}{\sigma_{A_i}}
\left(\frac{t}{\sigma_{A_i}}\right)^{a_{A_i}-1}
\exp\left\{
\log(1.5)X_{1i}+\log(1.5)X_{2i}+\log(1.5)X_{3i}
\right\},
\]
where \(a_{A_i}\) and \(\sigma_{A_i}\) denote the arm-specific shape and scale parameters, respectively.
The covariates \(X_{1i}, X_{2i}, X_{3i}\) were independently generated from \(\mathcal{N}(0,1^2)\).
To investigate the effect of covariate adjustment, we varied the number of covariates included in the analytical model, with \(p\in\{0,1,2,3\}\), where \(p=0\) corresponds to the unadjusted analysis.
The censoring time \(C_i\) was independently generated from \(\mathrm{Unif}(0,15)\).
The observed time and event indicator were defined as \(\tilde{T}_i=\min(T_i,C_i)\) and \(\Delta_i=I(T_i\leq C_i)\), respectively.
The treatment effect of interest was the dRMST at \(\tau=10\).

\begin{figure}[t]
\centering

\begin{subfigure}[t]{0.47\textwidth}
    \centering
    \includegraphics[width=\linewidth]{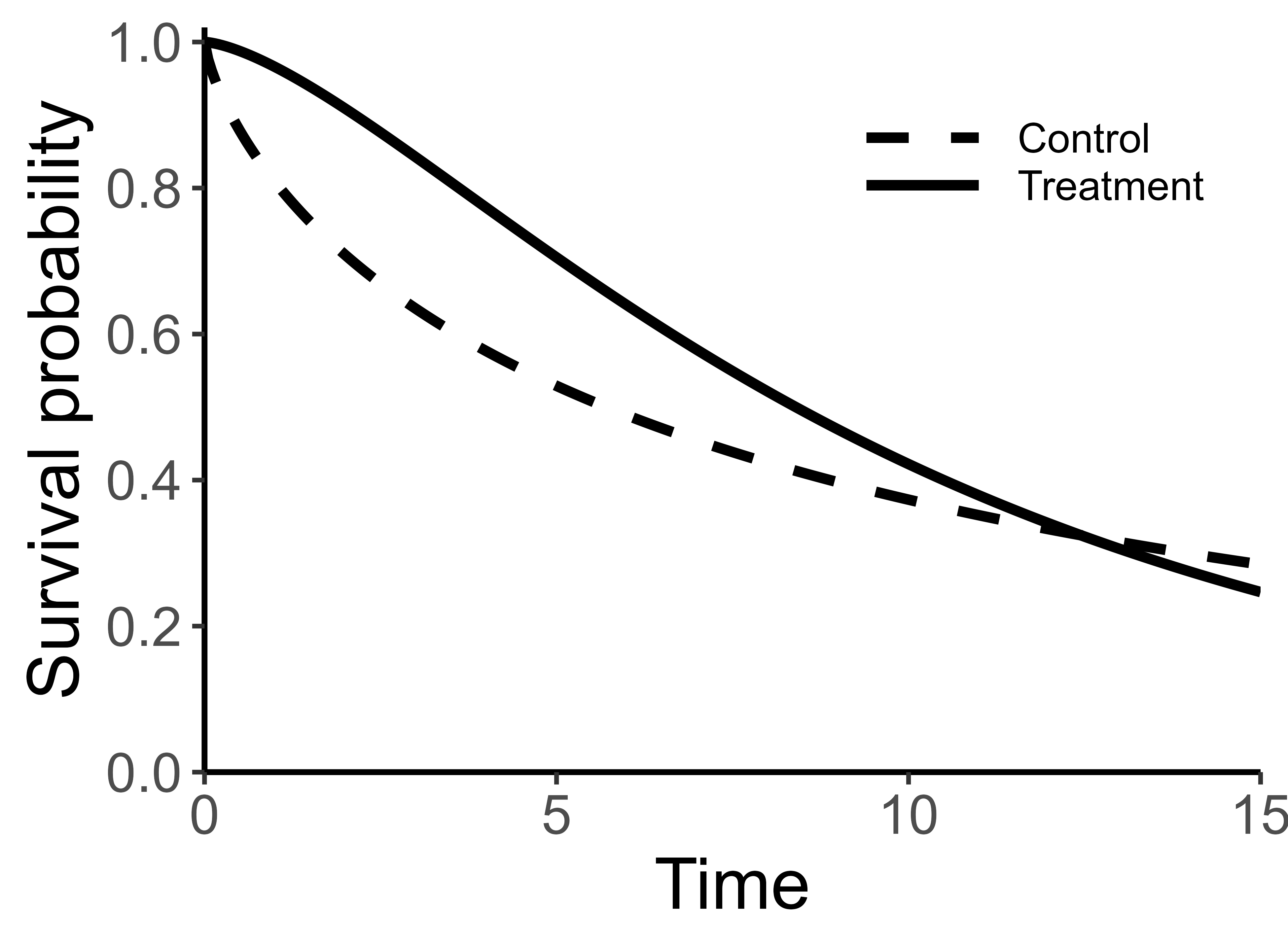}
    \caption{Scenario 1 (early treatment effect)}
    \label{fig:survival_scenario1}
\end{subfigure}
\hfill
\begin{subfigure}[t]{0.47\textwidth}
    \centering
    \includegraphics[width=\linewidth]{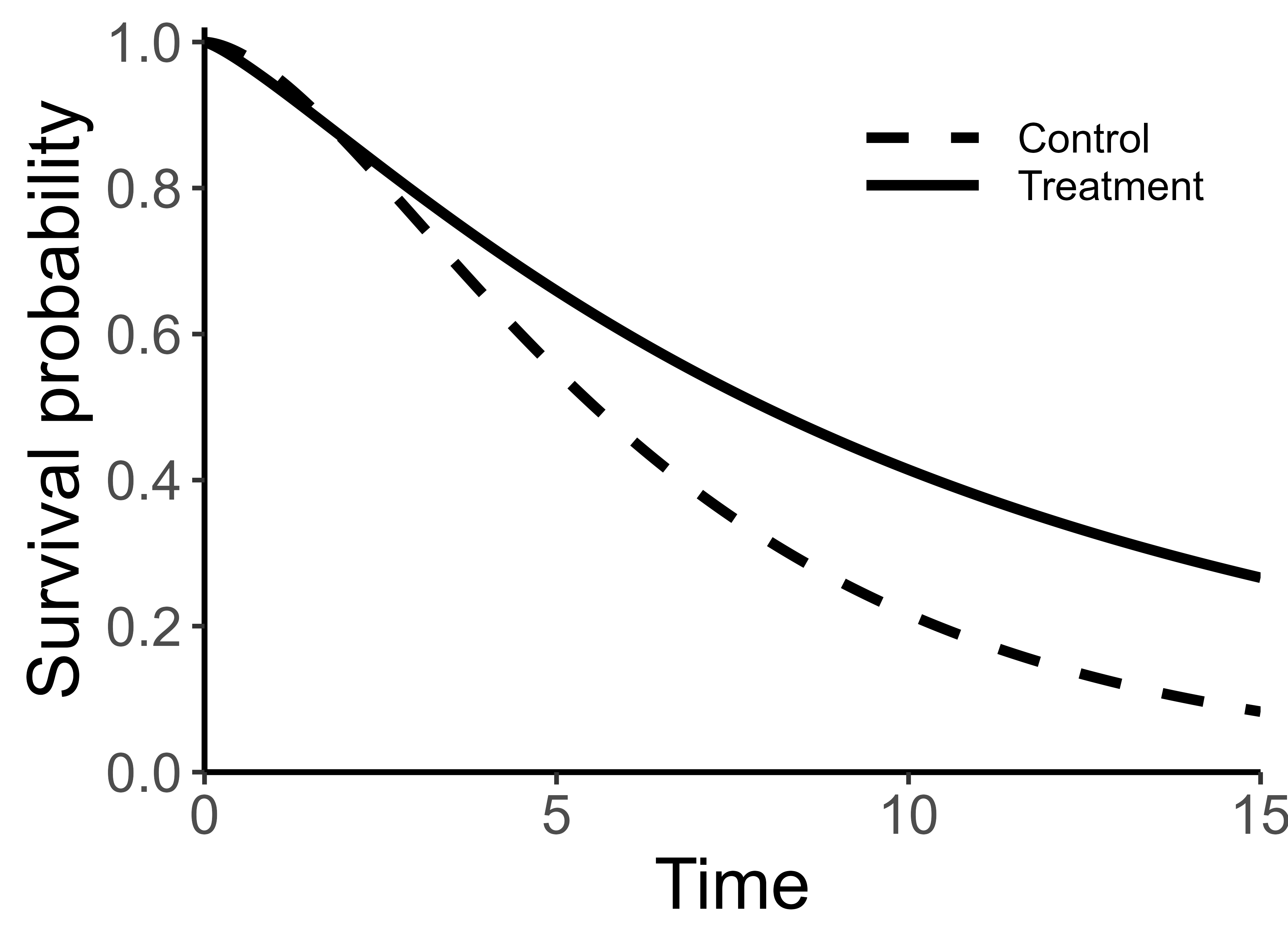}
    \caption{Scenario 2 (delayed treatment effect)}
    \label{fig:survival_scenario2}
\end{subfigure}

\caption{
Marginal survival curves under the two data-generating scenarios. 
The solid and dashed lines represent the treatment and control arms, respectively.
The survival curves were obtained by averaging the conditional survival functions over the covariate distribution.
}
\label{fig:simulation_survival}
\end{figure}

We considered two scenarios representing early and delayed effects, motivated by \citet{orsini2025bayesian}.
Scenario 1 represented an early effect, with Weibull parameters set to \((a_1,\sigma_1)=(1.49,11.11)\) for the treatment arm and \((a_0,\sigma_0)=(0.75,10.00)\) for the control arm, yielding a true dRMST of \(1.429\).
Scenario 2 represented a delayed effect, with the corresponding parameters set to \((a_1,\sigma_1)=(1.25,11.11)\) and \((a_0,\sigma_0)=(1.67,7.14)\), yielding a true dRMST of \(0.969\).
The true dRMST values were obtained by numerical integration of the marginal survival functions under each data-generating model.
Figure~\ref{fig:simulation_survival} shows the marginal survival curves under the two scenarios.

For each combination of scenario and sample size, \(100{,}000\) simulation replicates were generated.
Pseudo-observations were calculated using the pooled data from both treatment and control arms.
Datasets for which the calculation of pseudo-observations required extrapolation of the Kaplan--Meier estimator were discarded and regenerated \citep{horiguchi2020permutation}.

\subsection{Comparison methods}
All methods were based on pseudo-observations.
We compared the uncorrected and df-corrected proposed
methods with GEE \citep{andersen2004regression} and Bayesian GMM \citep{orsini2025bayesian}.
For GEE, we considered two sandwich variance estimators: the Huber--White estimator described in Section~\ref{sec:frequentist_po} and the HC3 estimator discussed in Section~\ref{subsec:normalize_weight}.
The latter is obtained by replacing the Huber--White estimator \(\hat{\Sigma}_n^{\mathrm{HW}}\) in \eqref{ordinary_sandwich_estimator} with
\[
\hat{\Sigma}_n^{\mathrm{HC3}}
=
\frac{1}{n}\sum_{i=1}^n
\bm{Z}_i\bm{Z}_i^\top
\left(
\hat{\theta}_{n,i}
-
\hat{\bm{\beta}}^\top\bm{Z}_i
\right)^2
(1-d_{ii})^{-2},
\]
where
\(
d_{ii}
=
\bm{Z}_i^\top
(
\sum_{j=1}^n
\bm{Z}_j\bm{Z}_j^\top
)^{-1}
\bm{Z}_i
\)
denotes the leverage of subject $i$.

For Bayesian GMM and the proposed methods, samples from the corresponding generalized posterior distributions were obtained using the No-U-Turn sampler (NUTS) implemented in Stan.
Four independent MCMC chains were run for each method, with \(2{,}000\) warm-up iterations followed by \(5{,}000\) sampling iterations per chain.
Convergence was assessed using the convergence diagnostic \(\hat{R}\).
For Bayesian GMM, simulation replicates with \(\hat{R}>1.05\) for at least one parameter were excluded from the performance evaluation.
The numbers of retained simulation replicates for Bayesian GMM are reported in Supplementary Table S1.
For all Bayesian methods, independent \(\mathcal{N}(0,20^2)\) and \(\mathcal{N}(0,10^2)\) priors were assigned to the intercept and other regression coefficients, respectively.
Given the scale of RMST with \(\tau=10\), we specified a larger prior standard deviation for the intercept than for the other regression coefficients.

\subsection{Performance measures}
The performance of each method was evaluated in terms of average bias, root mean squared error (RMSE), coverage probability, and average interval width.
For the Bayesian methods, posterior means were used as point estimates.
Average bias was defined as the mean difference between the point estimates and the true dRMST, and RMSE was calculated from the point estimates across simulation replicates.
For interval estimation, $95\%$ Wald confidence intervals were constructed for GEE, whereas equal-tailed $95\%$ credible intervals were constructed for the Bayesian methods.
Coverage probability was defined as the proportion of intervals containing the true dRMST, and average interval width was calculated as the mean width of the intervals across simulation replicates.

\subsection{Results}
\begin{table}[!htbp]
\centering
\caption{Performance of GEE, Bayesian GMM, and the proposed methods under early (Scenario 1) and delayed (Scenario 2) treatment effects for $n=50$}
\label{tab:simulation_n50}
\begin{threeparttable}
\footnotesize
\setlength{\tabcolsep}{4pt}
\renewcommand{\arraystretch}{0.95}
\begin{tabular}{cclrrrr}
\toprule
Scenario & $p$ & Method & Avg. bias & RMSE & Coverage (\%) & Avg. width \\
\midrule
\multirow[t]{20}{*}{$1$} & \multirow[t]{5}{*}{$0$} & GEE (Huber--White) & $0.000$ & $1.134$ & $93.9$ & $4.363$ \\
 &  & GEE (HC3) & $0.000$ & $1.134$ & $94.9$ & $4.544$ \\
 &  & Bayesian GMM & $-0.008$ & $1.119$ & $95.1$ & $4.531$ \\
 &  & Proposed (uncorrected) & $-0.007$ & $1.120$ & $94.0$ & $4.328$ \\
 &  & Proposed (df-corrected) & $-0.008$ & $1.119$ & $95.0$ & $4.510$ \\
\cmidrule(lr){2-7}
 & \multirow[t]{5}{*}{$1$} & GEE (Huber--White) & $0.000$ & $1.118$ & $93.6$ & $4.249$ \\
 &  & GEE (HC3) & $0.000$ & $1.118$ & $95.0$ & $4.520$ \\
 &  & Bayesian GMM & $-0.017$ & $1.114$ & $97.2$ & $5.854$ \\
 &  & Proposed (uncorrected) & $-0.005$ & $1.108$ & $93.7$ & $4.246$ \\
 &  & Proposed (df-corrected) & $-0.006$ & $1.107$ & $94.9$ & $4.475$ \\
\cmidrule(lr){2-7}
 & \multirow[t]{5}{*}{$2$} & GEE (Huber--White) & $0.000$ & $1.100$ & $93.2$ & $4.130$ \\
 &  & GEE (HC3) & $0.000$ & $1.100$ & $95.1$ & $4.490$ \\
 &  & Bayesian GMM & $-0.131$ & $1.175$ & $99.9$ & $17.110$ \\
 &  & Proposed (uncorrected) & $-0.004$ & $1.094$ & $93.6$ & $4.191$ \\
 &  & Proposed (df-corrected) & $-0.004$ & $1.093$ & $95.2$ & $4.475$ \\
\cmidrule(lr){2-7}
 & \multirow[t]{5}{*}{$3$} & GEE (Huber--White) & $0.002$ & $1.081$ & $92.8$ & $4.009$ \\
 &  & GEE (HC3) & $0.002$ & $1.081$ & $95.3$ & $4.456$ \\
 &  & Bayesian GMM & $-0.459$ & $1.436$ & $100.0$ & $31.214$ \\
 &  & Proposed (uncorrected) & $-0.001$ & $1.078$ & $93.6$ & $4.148$ \\
 &  & Proposed (df-corrected) & $-0.002$ & $1.077$ & $95.5$ & $4.490$ \\
\midrule
\multirow[t]{20}{*}{$2$} & \multirow[t]{5}{*}{$0$} & GEE (Huber--White) & $0.005$ & $1.056$ & $94.2$ & $4.087$ \\
 &  & GEE (HC3) & $0.005$ & $1.056$ & $95.1$ & $4.257$ \\
 &  & Bayesian GMM & $0.001$ & $1.044$ & $95.3$ & $4.250$ \\
 &  & Proposed (uncorrected) & $0.002$ & $1.045$ & $94.2$ & $4.058$ \\
 &  & Proposed (df-corrected) & $0.002$ & $1.044$ & $95.2$ & $4.229$ \\
\cmidrule(lr){2-7}
 & \multirow[t]{5}{*}{$1$} & GEE (Huber--White) & $0.006$ & $1.040$ & $93.9$ & $3.976$ \\
 &  & GEE (HC3) & $0.006$ & $1.040$ & $95.3$ & $4.230$ \\
 &  & Bayesian GMM & $0.007$ & $1.041$ & $97.5$ & $5.697$ \\
 &  & Proposed (uncorrected) & $0.007$ & $1.032$ & $94.0$ & $3.977$ \\
 &  & Proposed (df-corrected) & $0.006$ & $1.031$ & $95.3$ & $4.193$ \\
\cmidrule(lr){2-7}
 & \multirow[t]{5}{*}{$2$} & GEE (Huber--White) & $0.008$ & $1.022$ & $93.5$ & $3.863$ \\
 &  & GEE (HC3) & $0.008$ & $1.022$ & $95.4$ & $4.201$ \\
 &  & Bayesian GMM & $-0.024$ & $1.118$ & $99.9$ & $17.958$ \\
 &  & Proposed (uncorrected) & $0.010$ & $1.016$ & $94.0$ & $3.925$ \\
 &  & Proposed (df-corrected) & $0.010$ & $1.016$ & $95.4$ & $4.191$ \\
\cmidrule(lr){2-7}
 & \multirow[t]{5}{*}{$3$} & GEE (Huber--White) & $0.010$ & $1.001$ & $93.2$ & $3.745$ \\
 &  & GEE (HC3) & $0.010$ & $1.001$ & $95.6$ & $4.165$ \\
 &  & Bayesian GMM & $-0.127$ & $1.363$ & $100.0$ & $31.785$ \\
 &  & Proposed (uncorrected) & $0.015$ & $0.998$ & $94.1$ & $3.881$ \\
 &  & Proposed (df-corrected) & $0.015$ & $0.997$ & $95.8$ & $4.202$ \\
\bottomrule
\end{tabular}
\begin{tablenotes}[flushleft]
\footnotesize
\item 
$p$: number of covariates included in the regression model;
Avg. bias: average bias;
RMSE: root mean squared error;
Avg. width: average width of the $95\%$ confidence or credible intervals.
\end{tablenotes}
\end{threeparttable}
\end{table}

Table~\ref{tab:simulation_n50} summarizes the simulation results for $n=50$ under both scenarios.
The complete results for all sample sizes are provided in Supplementary Tables S2--S9.

For $n=50$ (Table~\ref{tab:simulation_n50}), the RMSE of GEE and the proposed methods decreased as the number of adjusted covariates increased in both scenarios.
In contrast, the RMSE of Bayesian GMM was higher when three covariates were included than in the unadjusted analysis.
The average bias of GEE and the proposed methods remained close to zero as more covariates were included, whereas Bayesian GMM showed substantial negative average bias when three covariates were included, particularly in Scenario $1$.
For the remaining sample sizes (Supplementary Tables~S2--S5), GEE and the proposed methods also showed reductions in RMSE with additional covariate adjustment.
For Bayesian GMM, reductions in RMSE were generally observed at larger sample sizes ($n=100$ and $150$), but not consistently at smaller sample sizes.
The negative average bias of Bayesian GMM became less pronounced as the sample size increased.

For $n=50$ (Table~\ref{tab:simulation_n50}), coverage probabilities and average interval widths were similar across methods in the unadjusted analysis.
As the number of adjusted covariates increased, Bayesian GMM showed substantial overcoverage and a marked increase in average interval width.
When three covariates were included, its coverage probability reached $100.0\%$ in both scenarios, with average interval widths of $31.214$ and $31.785$ in Scenarios $1$ and $2$, respectively.
In contrast, the uncorrected proposed method yielded coverage probabilities of $93.6\%$ and $94.1\%$ and average interval widths of $4.148$ and $3.881$, respectively.
Although both GEE with the Huber--White estimator and the uncorrected proposed method showed coverage probabilities below the nominal $95\%$ level, the coverage probability decreased with additional covariate adjustment for the former but remained relatively stable for the latter.
The df-corrected proposed method achieved coverage probabilities of $95.5\%$ and $95.8\%$ and average interval widths of $4.490$ and $4.202$ when three covariates were included in Scenarios $1$ and $2$, respectively.
These results were comparable to those of GEE with the HC3 estimator.
Both methods maintained coverage probabilities close to the nominal level, with slight overcoverage as the number of adjusted covariates increased.
For the remaining sample sizes (Supplementary Tables~S6--S9), coverage probabilities for all methods became closer to the nominal level as the sample size increased.
The marked increase in average interval width with additional covariate adjustment observed for Bayesian GMM also became less pronounced at larger sample sizes.

\section{Application to clinical trial data}
We applied the proposed methods to individual-level patient data from Project Data Sphere (\url{https://www.projectdatasphere.org/}), a data-sharing platform for oncology clinical trials. 
The data were obtained from a randomized phase II trial involving patients with extensive-stage small cell lung cancer \citep{salgia2017randomized}. 
Among the $89$ patients in the efficacy dataset available through Project Data Sphere, baseline Eastern Cooperative Oncology Group performance status (ECOG PS) was missing for $3$ patients. 
These patients were excluded, resulting in a complete-case sample of 86 patients ($45$ patients in the treatment arm and $41$ patients in the control arm). 
Both the unadjusted and covariate-adjusted analyses were performed using these $86$ patients.
The treatment arm received LY2510924 in combination with carboplatin and etoposide, whereas the control arm received carboplatin and etoposide. 
The outcome of interest was progression-free survival (PFS).
The original trial did not demonstrate a statistically significant improvement in PFS with the addition of LY2510924 \citep{salgia2017randomized}. 
Supplementary Figure~\ref{fig:km_pfs} shows the Kaplan--Meier curves for PFS in the treatment and control arms.
The curves cross, suggesting that the PH assumption may not hold. 
In such settings, RMST may provide a useful alternative measure of treatment effect, as it does not require the PH assumption. 
The restriction time for RMST was set to \(\tau=6\) months, approximately corresponding to the median PFS in both arms.

We considered both unadjusted and covariate-adjusted analyses of dRMST. 
The covariate-adjusted analysis included baseline ECOG PS, sex, and age. 
The baseline characteristics of the patients included in the analysis are summarized in Supplementary Table~S10. 
ECOG PS and sex were treated as categorical variables, whereas age was treated as a continuous variable. 
Specifically, we considered the following regression model for the conditional RMST:
\(
\mathrm{E}[\min(T_i,\tau)\mid
A_i,\mathrm{ECOG}_i,\mathrm{Sex}_i,\mathrm{Age}_i]
=
\beta_{\mathrm{int}}+\delta A_i
\allowbreak
+\beta_{\mathrm{ECOG1}}I(\mathrm{ECOG}_i=\nobreak 1)
\allowbreak
+\beta_{\mathrm{ECOG2}}I(\mathrm{ECOG}_i=\nobreak 2)
\allowbreak
+\beta_{\mathrm{Sex}}I(\mathrm{Sex}_i=\nobreak\mathrm{Female})
\allowbreak
+\beta_{\mathrm{Age}}\mathrm{Age}_i
\),
where \(\mathrm{ECOG}_i\) denotes the ECOG PS for patient \(i\). 
To account for right censoring, we fitted the regression model using pseudo-observations as the response, as described in Section 2. 
We compared the same methods as in the simulation study (Section 5).
For all Bayesian methods, we assigned independent \(\mathcal{N}(0,10^2)\) priors to each regression coefficient.
In both the unadjusted and covariate-adjusted analyses, \(\hat{R}\leq 1.05\) was satisfied for all parameters across the Bayesian methods.

\begin{table}[t]
\centering
\caption{Estimation results for the difference in restricted mean survival time (RMST) between the treatment and control arms at $6$ months}
\label{tab:real_data}
\begin{threeparttable}
\small
\begin{tabular}{@{}llcccc@{}}
\toprule
Method & Adjustment & Estimate & SE/SD
& $95\%$ CI/CrI & Width \\
\midrule
GEE (Huber--White)
    & Unadjusted & $0.228$ & $0.329$
    & ($-0.417, 0.872$) & $1.289$ \\
    & Adjusted & $0.239$ & $0.348$
    & ($-0.443, 0.921$) & $1.364$ \\
\addlinespace

GEE (HC3)
    & Unadjusted & $0.228$ & $0.337$
    & ($-0.432, 0.888$) & $1.320$ \\
    & Adjusted & $0.239$ & $0.375$
    & ($-0.496, 0.975$) & $1.471$ \\
\addlinespace

Bayesian GMM
    & Unadjusted & $0.232$ & $0.337$
    & ($-0.429, 0.896$) & $1.324$ \\
    & Adjusted & $0.651$ & $1.346$
    & ($-2.108, 3.570$) & $5.677$ \\
\addlinespace

Proposed (uncorrected)
    & Unadjusted & $0.228$ & $0.324$
    & ($-0.412, 0.859$) & $1.271$ \\
    & Adjusted & $0.279$ & $0.351$
    & ($-0.419, 0.951$) & $1.370$ \\
\addlinespace

Proposed (df-corrected)
    & Unadjusted & $0.232$ & $0.336$
    & ($-0.430, 0.893$) & $1.323$ \\
    & Adjusted & $0.280$ & $0.370$
    & ($-0.460, 0.989$) & $1.450$ \\
\bottomrule
\end{tabular}

\begin{tablenotes}[flushleft]
\footnotesize
\item 
\textit{Note:}
Point estimates are posterior means for Bayesian methods.
SE denotes the robust standard error obtained using the Huber--White or HC3 variance estimator for GEE, whereas SD denotes the standard deviation of the generalized posterior distribution for Bayesian methods.
CI and CrI denote confidence interval and credible interval, respectively.
Width denotes the width of the corresponding confidence or credible interval.
All estimates and uncertainty measures are expressed in months.
\end{tablenotes}
\end{threeparttable}
\end{table}

Table~\ref{tab:real_data} summarizes the estimates of the dRMST at \(\tau=6\) and the corresponding uncertainty measures.
In the unadjusted analysis, point estimates and interval widths were similar across methods.
After covariate adjustment, Bayesian GMM yielded a larger point estimate than GEE and the proposed methods, which continued to yield similar estimates.
Although interval widths increased with covariate adjustment for all methods, the increase was substantially greater for Bayesian GMM.
In contrast, the proposed methods yielded credible interval widths comparable to the confidence interval widths obtained using GEE.
All $95\%$ confidence and credible intervals included zero.
Supplementary Figure~\ref{fig:posterior_density} illustrates the generalized posterior densities obtained using Bayesian GMM and the proposed methods. 
The distributions were similar in the unadjusted analysis, whereas the generalized posterior distribution of Bayesian GMM exhibited substantially greater dispersion than those of the proposed methods in the covariate-adjusted analysis.

\section{Discussion}
In this study, we investigated Bayesian GMM based on pseudo-observations within the framework of general Bayesian inference, focusing on the asymptotic properties of the associated generalized posterior distribution and its relationship with the corresponding frequentist estimator based on GEE with the ordinary sandwich variance estimator. 
We showed that, under appropriate regularity conditions, point estimates and credible intervals from Bayesian GMM are asymptotically equivalent to the corresponding point estimates and confidence intervals obtained using GEE. 
We then proposed a generalized Bayesian method based on Bayesian GMM that normalizes the weighting matrix in the GMM objective function and specifies the learning rate accordingly, aiming to bring the coverage probabilities of credible intervals for dRMST closer to the nominal level in small samples with covariate adjustment. 
The proposed method was also shown to have the same asymptotic properties as Bayesian GMM under appropriate regularity conditions.

The simulation results showed that Bayesian GMM exhibited substantial overcoverage of credible intervals and a marked increase in average credible interval width as the number of adjusted covariates increased in small samples.
Moreover, Bayesian GMM did not consistently exhibit reductions in RMSE with additional covariate adjustment.
In contrast, both the uncorrected and df-corrected proposed methods exhibited reductions in RMSE with additional covariate adjustment and substantially alleviated this overcoverage. 
In particular, the reduction in overcoverage observed even without the df correction suggests that the combination of weighting matrix normalization and the corresponding learning rate specification may have contributed to improved credible interval estimation performance. 
Although the uncorrected proposed method generally showed undercoverage of credible intervals, its coverage probabilities remained relatively stable as the number of adjusted covariates increased, whereas those of GEE confidence intervals based on the Huber--White estimator decreased.
Incorporating the df correction into the proposed method brought the credible interval coverage probabilities closer to the nominal level and yielded credible interval estimation performance comparable to that of GEE confidence intervals based on the HC3 estimator. 
However, both the df-corrected proposed method and GEE with the HC3 estimator showed slight increases in overcoverage of their credible and confidence intervals, respectively, as the number of adjusted covariates increased in small samples, and these increases became smaller at larger sample sizes. 
Furthermore, as the sample size increased, the overcoverage of Bayesian GMM credible intervals and the undercoverage of the uncorrected proposed method's credible intervals and GEE confidence intervals based on the Huber--White estimator became less pronounced. 
These findings suggest that the df correction may mitigate the undercoverage of the uncorrected proposed method's credible intervals in small samples, yielding coverage probabilities comparable to those of GEE confidence intervals based on the HC3 estimator.
Consistent with the simulation results for small samples, the real-data application showed a substantial increase in credible interval width for Bayesian GMM after covariate adjustment, whereas the proposed methods yielded credible interval widths comparable to the confidence interval widths obtained using GEE.

The proposed method has several limitations. 
First, because the proposed method uses pseudo-observations based on the Kaplan--Meier estimator, it relies on the assumption of completely independent censoring.
Second, the df correction is heuristic, as the assumptions underlying the degrees-of-freedom formula used to motivate it do not hold in the present setting. 
Third, our numerical evaluation was limited to settings with independent, weakly informative priors, and the finite-sample performance under hierarchical or shrinkage priors remains unclear. For example, random effects could be introduced to account for variation in RMST across centers or other clusters, building on existing random-effects RMST approaches \citep{hanada2026random}. 
Shrinkage priors, such as the horseshoe prior, could be explored to shrink the effects of less relevant covariates and facilitate variable selection when adjusting for a large number of covariates. 
Although these extensions are also possible with Bayesian GMM, the substantial overcoverage observed in our small-sample simulations may remain a concern in more complex models, particularly when the number of parameters increases. 
Since the proposed method alleviated this overcoverage while retaining the flexibility of general Bayesian inference, it provides a promising basis for investigating such extensions.
\section{Acknowledgments}
This publication is based on research using information obtained from \url{www.projectdatasphere.org}, which is maintained by \textit{Project Data Sphere}.
Neither \textit{Project Data Sphere} nor the owner(s) of any information from the web site have contributed to, approved or are in any way responsible for the contents
of this publication.
The computations in this study were performed at the Institute of Statistical Mathematics, Tokyo, Japan.
This study was carried out under the ISM Cooperative Research Program (2025-ISMCRP-0019, 2026-ISMCRP-0009).
This work was supported by JSPS KAKENHI Grant Number JP24K20739.

\clearpage
\setcounter{page}{1}
\setcounter{section}{0}
\setcounter{subsection}{0}
\setcounter{equation}{0}
\setcounter{figure}{0}
\setcounter{table}{0}
\setcounter{footnote}{0}
\setcounter{theorem}{0}
\setcounter{defi}{0}
\setcounter{theo}{0}
\setcounter{assu}{0}
\setcounter{esti}{0}
\setcounter{lemm}{0}
\setcounter{algo}{0}
\setcounter{prop}{0}
\setcounter{note}{0}
\renewcommand{\thesection}{Appendix \Alph{section}}
\renewcommand{\thesubsection}{\Alph{section}.\arabic{subsection}}
\renewcommand{\theequation}{\Alph{section}.\arabic{equation}}
\renewcommand{\thetable}{S\arabic{table}}
\renewcommand{\thefigure}{S\arabic{figure}}
\renewcommand{\tablename}{Table}
\renewcommand{\figurename}{Figure}
\renewcommand{\bibnumfmt}[1]{[S#1]}
\renewcommand{\citenumfont}[1]{S#1}
\setcounter{secnumdepth}{3}
\normalsize
\doublespacing

\titleformat{\section}
  {\normalfont\large\bfseries}
  {\thesection}{1em}{}

\titleformat{\subsection}
  {\normalfont\normalsize\bfseries}
  {\thesubsection}{1em}{}

\begin{center}
{\LARGE Supplementary Material for General Bayesian Inference for Covariate-Adjusted Restricted Mean Survival Time Using Pseudo-Observations\par}
\end{center}
\vspace{1em}

\section{Regularity conditions and proof of Theorem 1}
\label{sec:supp_proof_theorem1}

We provide the regularity conditions and a proof of Theorem~1 based on the quasi-posterior asymptotic theory of \citet{supp:chernozhukov2003mcmc}. 
The proof allows the pseudo-observations to be dependent across subjects.

\subsection{Notation and regularity conditions}

Let $\Theta\subset\mathbb{R}^{q}$ denote the parameter space for $\bm{\beta}$, and let $\bm{\beta}_0\in\Theta$ be the true regression parameter.
For $\bm{Z}_i=\{(1,A_i,\bm{X}_i^\top)\}^\top$, define the sample and population moment functions by
\begin{align*}
U_n(\bm{\beta})
&=\frac{1}{n}\sum_{i=1}^{n}
\bm{Z}_i\bigl(\hat{\theta}_{n,i}-\bm{\beta}^\top\bm{Z}_i\bigr),
\\
U(\bm{\beta})
&=\mathrm{E}\!\left[
\bm{Z}_i\bigl\{\min(T_i,\tau)-\bm{\beta}^\top\bm{Z}_i\bigr\}
\right].
\end{align*}
Here $\hat{\theta}_{n,i}$ is the pseudo-observation for $\mathrm{RMST}(\tau)$. 
Correct specification of the conditional RMST model is assumed in condition (iv) below.
Set
\begin{equation}
\label{eq:supp_gram}
\bm{\Gamma}=\mathrm{E}[\bm{Z}_i\bm{Z}_i^\top],
\qquad
\bm{\Gamma}_n=\frac{1}{n}\sum_{i=1}^{n}\bm{Z}_i\bm{Z}_i^\top.
\end{equation}
For an arbitrary weighting matrix $W_n^\dagger(\bm{\beta})$, consider the loss function
\begin{equation*}
J(\bm{D},\bm{\beta})
=nU_n(\bm{\beta})^\top W_n^\dagger(\bm{\beta})U_n(\bm{\beta})
\end{equation*}
and the generalized posterior density
\begin{equation*}
\pi(\bm{\beta}\mid\bm{D})
\propto
\exp\bigl\{-\eta J(\bm{D},\bm{\beta})\bigr\}\pi(\bm{\beta}),
\qquad \bm{\beta}\in\Theta.
\end{equation*}
The learning rate is denoted by $\eta$ to allow a data-dependent specification; a fixed learning rate is a special case. 
Throughout, $\|\cdot\|$ denotes the Euclidean norm or its induced matrix norm, and $q$ is fixed as $n\to\infty$.

We assume the following conditions.
\begin{enumerate}
\item[(i)] The parameter space $\Theta$ is a compact, convex subset of $\mathbb{R}^{q}$, and $\bm{\beta}_0$ belongs to the interior of $\Theta$.

\item[(ii)] The prior density $\pi(\bm{\beta})$ is continuous and uniformly positive on $\Theta$.

\item[(iii)] The learning rate satisfies $\eta>0$ and $\eta\xrightarrow{p}\eta_0$ for some constant $\eta_0>0$.

\item[(iv)] The observations
$\{(T_i,C_i,\bm{Z}_i)\}_{i=1}^{n}$ are independent and identically distributed, with completely independent censoring $C_i\perp(T_i,\bm{Z}_i)$. 
The distributions of $T_i$ and $C_i$ are continuous on $[0,\tau]$, where $\tau>0$ is fixed, and $P\{\min(T_i,C_i)\ge\tau\}>0$.
Furthermore, $\mathrm{E}[\|\bm{Z}_i\|^4]<\infty$, $\bm{\Gamma}$ is nonsingular, and the conditional RMST model is correctly specified:
\begin{equation*}
\mathrm{E}[\min(T_i,\tau)\mid\bm{Z}_i]
=\bm{\beta}_0^\top\bm{Z}_i.
\end{equation*}
The asymptotic covariance matrix $\Sigma$ of $\sqrt{n}U_n(\bm{\beta}_0)$ is positive definite.
\item[(v)] For any $\varepsilon>0$ such that
$\Theta_{\varepsilon} =\{\bm{\beta}\in\Theta:\|\bm{\beta}-\bm{\beta}_0\|\ge\varepsilon\}$
is nonempty, there exists $c_{\varepsilon}>0$ such that
\begin{equation}
\label{eq:supp_weight_global}
P\!\left\{
\inf_{\bm{\beta}\in\Theta_{\varepsilon}}
\lambda_{\min}\bigl(W_n^\dagger(\bm{\beta})\bigr)
\ge c_{\varepsilon}
\right\}\longrightarrow1.
\end{equation}
Furthermore, for a fixed positive-definite matrix $W^\dagger\in\mathbb{R}^{q\times q}$ and any deterministic sequence $\delta_n>0$ with $\delta_n\to0$,
\begin{equation}
\label{eq:supp_weight_local}
\sup_{\|\bm{\beta}-\bm{\beta}_0\|\le\delta_n}
\bigl\|W_n^\dagger(\bm{\beta})-W^\dagger\bigr\|
\xrightarrow{p}0.
\end{equation}
\end{enumerate}

\subsection{Conditions for the quasi-posterior limit theorem}
\label{subsec:supp_CH_conditions}

To clarify the application of Theorem~1 of \citet{supp:chernozhukov2003mcmc}, we state their Assumptions~1--4 in the notation of the present study. 
Following their notation, we write $L_n(\bm{\beta})$ for the criterion function appearing in the exponential updating factor.
Here $L_n$ is not a log-likelihood; it is the negative loss function \(J(\bm{D}, \bm{\beta})\) scaled by the learning rate \(\eta\):
\begin{equation}
\label{eq:supp_CH_criterion}
L_n(\bm{\beta})
=
- \eta J(\bm{D}, \bm{\beta})
=-\eta nU_n(\bm{\beta})^\top
W_n^\dagger(\bm{\beta})U_n(\bm{\beta}).
\end{equation}

\par\medskip\noindent\textit{Assumption 1.}\enspace
The parameter space $\Theta$ is compact and convex, with $\bm{\beta}_0\in\operatorname{int}(\Theta)$.

\par\medskip\noindent\textit{Assumption 2.}\enspace
This assumption concerns an auxiliary decision-loss function $\rho_n(\bm{u})=\rho(\sqrt{n}\,\bm{u})$ and a prior density.
The function $\rho$ is nonnegative, vanishes only at $\bm{u}=\bm{0}$, is convex, and is bounded above by $1+\|\bm{u}\|^p$ for some finite $p\ge 1$. For each positive-definite matrix $B$, the function
\begin{equation}
\label{eq:supp_CH_penalty_condition}
\bm{c}\longmapsto
\int_{\mathbb{R}^{q}}
\rho(\bm{u}-\bm{c})
\exp(-\bm{u}^{\top}B\bm{u})\,d\bm{u}
\end{equation}
has a unique minimizer in $\mathbb{R}^{q}$.
The prior density $\pi(\bm{\beta})$ is continuous and uniformly positive on $\Theta$.

\par\medskip\noindent\textit{Assumption 3.}\enspace
For any $\varepsilon>0$ for which
$\Theta_\varepsilon
=\{\bm{\beta}\in\Theta:\|\bm{\beta}-\bm{\beta}_0\|\ge\varepsilon\}$
is nonempty, there exists $\xi>0$ such that
\begin{equation*}
P\!\left\{
\sup_{\bm{\beta}\in\Theta_\varepsilon}
\frac{L_n(\bm{\beta})-L_n(\bm{\beta}_0)}{n}
\le-\xi\right\}\longrightarrow1.
\end{equation*}

\par\medskip\noindent\textit{Assumption 4.}\enspace
The criterion admits a local quadratic expansion of the form
\begin{equation}
\label{eq:supp_CH_expansion_requirement}
L_n(\bm{\beta})-L_n(\bm{\beta}_0)
=(\bm{\beta}-\bm{\beta}_0)^\top\Delta_n(\bm{\beta}_0)
-\frac{n}{2}(\bm{\beta}-\bm{\beta}_0)^\top
J(\bm{\beta}_0)(\bm{\beta}-\bm{\beta}_0)
+R_n(\bm{\beta}),
\end{equation}
where the following properties hold in the present specialization:
\begin{enumerate}
\item[(i)] The expansion
\eqref{eq:supp_CH_expansion_requirement} holds.
\item[(ii)] $\Delta_n(\bm{\beta}_0)$ satisfies
\begin{equation*}
\Omega^{-1/2}\frac{\Delta_n(\bm{\beta}_0)}{\sqrt{n}}
\xrightarrow{d}\mathcal{N}_q(\bm{0},I_q).
\end{equation*}
\item[(iii)] The matrices $J(\bm{\beta}_0)$ and $\Omega$ are finite and positive definite.
\item[(iv)] For any $\varepsilon>0$, sufficiently small $\delta>0$ and sufficiently large $M>0$ can be chosen so that
\begin{equation*}
\limsup_{n\to\infty}P\!\left\{
\sup_{M/\sqrt{n}\le\|\bm{\beta}-\bm{\beta}_0\|\le\delta}
\frac{|R_n(\bm{\beta})|}
{n\|\bm{\beta}-\bm{\beta}_0\|^2}>\varepsilon
\right\}<\varepsilon
\end{equation*}
and
\begin{equation*}
\lim_{n\to\infty}P\!\left\{
\sup_{\|\bm{\beta}-\bm{\beta}_0\|\le M/\sqrt{n}}
|R_n(\bm{\beta})|>\varepsilon
\right\}=0.
\end{equation*}
\end{enumerate}
Here $\Omega$ is the limiting covariance matrix of $\Delta_n(\bm{\beta}_0)/\sqrt{n}$. If measurability of a supremum is not ensured, the probabilities above are interpreted as outer probabilities, as in \citet{supp:chernozhukov2003mcmc}. 

The auxiliary decision loss in Assumption~2 is distinct from $J(\bm{D},\bm{\beta})$ used to construct the generalized posterior. 
Although our result concerns the posterior distribution rather than a Laplace-type point estimator, Assumption~2 can be satisfied, for example, by taking $\rho(\bm{u})=\|\bm{u}\|^2$.
Indeed, this function satisfies the stated positivity, convexity, and growth requirements with $p=2$; the unique minimizer of \eqref{eq:supp_CH_penalty_condition} is $\bm{c}=\bm{0}$.
Condition (ii) guarantees the remaining requirement on the prior.
Thus, conditions (i) and (ii) ensure Assumptions~1 and~2.

We verify these assumptions directly rather than invoke Proposition~1 of \citet{supp:chernozhukov2003mcmc}, which provides sufficient conditions for GMM that include an information equality restriction that does not generally hold for pseudo-observations.

\subsection{Proof of Theorem 1}

\noindent\textit{Proof.}
We first establish the required properties of the sample and
population moment functions and then verify Assumptions~3 and~4 of \citet{supp:chernozhukov2003mcmc}, as stated in Section~\ref{subsec:supp_CH_conditions}.
Assumptions~1 and~2 have already been addressed above.

\paragraph{Preliminary results.}
We establish properties of the sample and population moment functions needed to verify Assumptions~3 and~4 of \citet{supp:chernozhukov2003mcmc}.
Under our regularity condition (iv), \citet[Section~4.3]{supp:overgaard2017asymptotic}
verify the assumptions of their Proposition~3.1 for the RMST functional and establish condition~(3.36) of their Theorem~3.4 through equation~(4.16).
For the identity link model, we take $\mu(\bm{\beta};\bm{Z})=\bm{\beta}^\top\bm{Z}$ and
$A(\bm{\beta};\bm{Z})=\bm{Z}$.
These functions are continuously differentiable in $\bm{\beta}$, and the integrability and domination conditions of Theorem~3.4 follow from $\mathrm{E}[\|\bm{Z}\|^4]<\infty$.
The full-rank condition follows from the nonsingularity of $\bm{\Gamma}$.
Consequently, Theorem~3.3 and the proof of Theorem~3.4 of \citet{supp:overgaard2017asymptotic} yield
\begin{equation}
\label{eq:supp_pseudo_CLT}
\sqrt{n}\,U_n(\bm{\beta}_0)
\xrightarrow{d}\mathcal{N}_{q}(\bm{0},\Sigma),
\end{equation}
where $\Sigma$ is the covariance matrix of the limiting normal distribution and is assumed positive definite in our regularity condition (iv).

Under the correctly specified conditional RMST model, the population moment function can be expressed as
\begin{align}
U(\bm{\beta})
=\mathrm{E}\!\left[
\bm{Z}_i\bigl\{
\mathrm{E}[\min(T_i,\tau)\mid\bm{Z}_i]
-\bm{\beta}^\top\bm{Z}_i
\bigr\}\right]
=\bm{\Gamma}(\bm{\beta}_0-\bm{\beta}).
\label{eq:supp_pop_linear}
\end{align}
Since $\bm{\Gamma}$ is nonsingular by condition (iv), $U(\bm{\beta})=\bm{0}$ if and only if $\bm{\beta}=\bm{\beta}_0$.
Moreover, $U$ is continuously differentiable, with
\begin{equation*}
G(\bm{\beta}_0)
=\left.\frac{\partial U(\bm{\beta})}{\partial\bm{\beta}^\top}
\right|_{\bm{\beta}=\bm{\beta}_0}
=-\bm{\Gamma},
\end{equation*}
which is also nonsingular.

By \eqref{eq:supp_gram}, the law of large numbers, and condition (iv),
\begin{equation}
\label{eq:supp_gram_convergence}
\bm{\Gamma}_n\xrightarrow{p}\bm{\Gamma}.
\end{equation}
Moreover, \eqref{eq:supp_pseudo_CLT} implies
\begin{equation}
\label{eq:supp_moment_order}
U_n(\bm{\beta}_0)=O_p(n^{-1/2}).
\end{equation}
The identity link model gives the exact relation
\begin{equation}
\label{eq:supp_Un_linear}
U_n(\bm{\beta})
=U_n(\bm{\beta}_0)
-\bm{\Gamma}_n(\bm{\beta}-\bm{\beta}_0).
\end{equation}
Combining \eqref{eq:supp_pop_linear}, \eqref{eq:supp_gram_convergence}, \eqref{eq:supp_moment_order}, and \eqref{eq:supp_Un_linear}, we obtain
\begin{align}
\sup_{\bm{\beta}\in\Theta}
\|U_n(\bm{\beta})-U(\bm{\beta})\|
\le \|U_n(\bm{\beta}_0)\|
+\|\bm{\Gamma}_n-\bm{\Gamma}\|
\sup_{\bm{\beta}\in\Theta}
\|\bm{\beta}-\bm{\beta}_0\|
=o_p(1),
\label{eq:supp_uniform_U}
\end{align}
since $\Theta$ is compact by condition (i).
Furthermore, for any deterministic sequence $\delta_n>0$ with $\delta_n\to0$,
\eqref{eq:supp_pop_linear} implies
\begin{equation*}
\sup_{\|\bm{\beta}-\bm{\beta}_0\|\le\delta_n}
\frac{
\|U(\bm{\beta})-U(\bm{\beta}_0)
-G(\bm{\beta}_0)(\bm{\beta}-\bm{\beta}_0)\|
}{
n^{-1/2}+\|\bm{\beta}-\bm{\beta}_0\|
}=0.
\end{equation*}
Similarly, \eqref{eq:supp_pop_linear}, \eqref{eq:supp_gram_convergence}, and \eqref{eq:supp_Un_linear} imply
\begin{align*}
\sup_{\|\bm{\beta}-\bm{\beta}_0\|\le\delta_n}
\frac{
\|\{U_n(\bm{\beta})-U_n(\bm{\beta}_0)\}
-\{U(\bm{\beta})-U(\bm{\beta}_0)\}\|
}{
n^{-1/2}+\|\bm{\beta}-\bm{\beta}_0\|
}
\le
\|\bm{\Gamma}_n-\bm{\Gamma}\|
=o_p(1).
\end{align*}

By Theorem~3.4 of \citet{supp:overgaard2017asymptotic}, there exists a solution $\hat{\bm{\beta}}$ to $U_n(\bm{\beta})=\bm{0}$ with probability approaching one, and this estimator is consistent and asymptotically normal.
Since $\bm{\Gamma}_n\xrightarrow{p}\bm{\Gamma}$ by \eqref{eq:supp_gram_convergence} and $\bm{\Gamma}$ is nonsingular, $\bm{\Gamma}_n$ is invertible with probability approaching one.
Thus, by \eqref{eq:supp_Un_linear}, this solution is unique and satisfies
\begin{equation}
\label{eq:supp_root}
\hat{\bm{\beta}}-\bm{\beta}_0
=\bm{\Gamma}_n^{-1}U_n(\bm{\beta}_0).
\end{equation}
Since $\bm{\beta}_0$ is an interior point of $\Theta$, $\hat{\bm{\beta}}\in\Theta$
with probability approaching one.

\paragraph{Verification of Assumption 3.}
Recall the criterion $L_n(\bm{\beta})$ defined in \eqref{eq:supp_CH_criterion}.
For an arbitrary fixed $\varepsilon>0$ with $\Theta_{\varepsilon}\ne\varnothing$, compactness and \eqref{eq:supp_pop_linear} imply
\begin{equation*}
m_{\varepsilon}
=\inf_{\bm{\beta}\in\Theta_{\varepsilon}}
\|U(\bm{\beta})\|>0.
\end{equation*}
By \eqref{eq:supp_uniform_U}, with probability approaching one,
\begin{equation}
\label{eq:supp_Un_lower}
\inf_{\bm{\beta}\in\Theta_{\varepsilon}}
\|U_n(\bm{\beta})\|\ge\frac{m_{\varepsilon}}{2}.
\end{equation}
Combining \eqref{eq:supp_weight_global} and \eqref{eq:supp_Un_lower}, we have, with probability approaching one,
\begin{equation}
\label{eq:supp_Q_lower}
\inf_{\bm{\beta}\in\Theta_{\varepsilon}}
U_n(\bm{\beta})^\top W_n^\dagger(\bm{\beta})
U_n(\bm{\beta})
\ge\frac{c_{\varepsilon}m_{\varepsilon}^{2}}{4}.
\end{equation}
On the other hand, \eqref{eq:supp_moment_order} and
\eqref{eq:supp_weight_local} yield
\begin{equation}
\label{eq:supp_Q0_small}
U_n(\bm{\beta}_0)^\top W_n^\dagger(\bm{\beta}_0)
U_n(\bm{\beta}_0)=O_p(n^{-1})=o_p(1).
\end{equation}
Since $P(\eta\ge\eta_0/2)\to1$ by condition (iii), equations \eqref{eq:supp_Q_lower} and \eqref{eq:supp_Q0_small} give
\begin{equation*}
P\!\left\{
\sup_{\bm{\beta}\in\Theta_{\varepsilon}}
\frac{L_n(\bm{\beta})-L_n(\bm{\beta}_0)}{n}
\le-\frac{\eta_0c_{\varepsilon}m_{\varepsilon}^{2}}{16}
\right\}\longrightarrow1.
\end{equation*}
This verifies Assumption 3.

\paragraph{Verification of Assumption 4.}

\par\medskip\noindent\textit{Assumption 4(i): Local quadratic expansion.}\enspace
Write
$\bm{d}=\bm{\beta}-\bm{\beta}_0$,
$\bm{e}_n=U_n(\bm{\beta}_0)$, and
$G=G(\bm{\beta}_0)=-\bm{\Gamma}$. Define
\begin{equation}
\label{eq:supp_r}
\bm{r}_n(\bm{\beta})
=U_n(\bm{\beta})-\bm{e}_n-G\bm{d}
=-(\bm{\Gamma}_n-\bm{\Gamma})\bm{d}.
\end{equation}
Thus $U_n(\bm{\beta})=\bm{e}_n+G\bm{d}+\bm{r}_n(\bm{\beta})$. 
To separate the random weighting matrix from its deterministic limit, define
\begin{equation}
\label{eq:supp_R1}
R_{1,n}(\bm{\beta})
=-\eta nU_n(\bm{\beta})^\top
\bigl\{W_n^\dagger(\bm{\beta})-W^\dagger\bigr\}
U_n(\bm{\beta}).
\end{equation}
Expanding the quadratic form around $\bm{\beta}_0$ gives
\begin{align}
L_n(\bm{\beta})-L_n(\bm{\beta}_0)
={}&-2\eta_0 n\bm{d}^\top G^\top W^\dagger\bm{e}_n
-\eta_0 n\bm{d}^\top G^\top W^\dagger G\bm{d}
+R_n(\bm{\beta}),
\label{eq:supp_quadratic_expansion}
\end{align}
where
\begin{align}
R_n(\bm{\beta})
={}&R_{1,n}(\bm{\beta})-R_{1,n}(\bm{\beta}_0)
+R_{2,n}(\bm{\beta})-R_{\eta,n}(\bm{\beta}),
\label{eq:supp_R_decomp}\\
R_{2,n}(\bm{\beta})
={}&-\eta n\Bigl[
2\bm{r}_n(\bm{\beta})^\top W^\dagger
(\bm{e}_n+G\bm{d})
+\bm{r}_n(\bm{\beta})^\top W^\dagger
\bm{r}_n(\bm{\beta})\Bigr],
\label{eq:supp_R2}\\
R_{\eta,n}(\bm{\beta})
={}&(\eta-\eta_0)n\Bigl[
2\bm{e}_n^\top W^\dagger G\bm{d}
+\bm{d}^\top G^\top W^\dagger G\bm{d}\Bigr].
\label{eq:supp_Reta}
\end{align}
Equation \eqref{eq:supp_quadratic_expansion} can therefore be written as
\begin{equation*}
L_n(\bm{\beta})-L_n(\bm{\beta}_0)
=\bm{d}^\top\Delta_n(\bm{\beta}_0)
-\frac{n}{2}\bm{d}^\top J(\bm{\beta}_0)\bm{d}
+R_n(\bm{\beta}),
\end{equation*}
with
\begin{align}
\Delta_n(\bm{\beta}_0)
&=-2\eta_0 nG^\top W^\dagger U_n(\bm{\beta}_0),
\label{eq:supp_Delta}\\
J(\bm{\beta}_0)
&=2\eta_0G^\top W^\dagger G.
\label{eq:supp_J}
\end{align}

\par\medskip\noindent\textit{Assumptions 4(ii) and 4(iii): Asymptotic normality and positive definiteness.}\enspace
By \eqref{eq:supp_pseudo_CLT} and \eqref{eq:supp_Delta},
\begin{equation*}
\frac{\Delta_n(\bm{\beta}_0)}{\sqrt{n}}
=-2\eta_0G^\top W^\dagger\sqrt{n}\,U_n(\bm{\beta}_0)
\xrightarrow{d}
\mathcal{N}_{q}(\bm{0},\Omega),
\end{equation*}
where
\begin{equation*}
\Omega=(2\eta_0)^2G^\top W^\dagger\Sigma W^\dagger G.
\end{equation*}
The matrices $J(\bm{\beta}_0)$ and $\Omega$ are finite and positive definite because $\eta_0>0$, $G$ is nonsingular, and $W^\dagger$ and $\Sigma$ are positive definite.
Therefore,
\begin{equation*}
\Omega^{-1/2}\frac{\Delta_n(\bm{\beta}_0)}{\sqrt{n}}
\xrightarrow{d}\mathcal{N}_{q}(\bm{0},I_q).
\end{equation*}
This verifies Assumptions 4(ii) and 4(iii).

\par\medskip\noindent
\textit{Assumption 4(iv): Control of the remainder.}\enspace
As shown in Appendix~A.5 of \citet{supp:chernozhukov2003mcmc}, Assumption~4(iv) is equivalent to their condition~(A.19).
Therefore, it suffices to show that, for any deterministic sequence $\delta_n>0$ with $\delta_n\to0$,
\begin{equation}
\label{eq:supp_R_goal}
\sup_{\|\bm{\beta}-\bm{\beta}_0\|\le\delta_n}
\frac{|R_n(\bm{\beta})|}
{1+n\|\bm{\beta}-\bm{\beta}_0\|^2}=o_p(1).
\end{equation}

To establish this result, let
\begin{equation*}
b_n(\bm{\beta})
=n^{-1/2}+\|\bm{\beta}-\bm{\beta}_0\|.
\end{equation*}
For $x\ge0$,
\begin{equation}
\label{eq:supp_basic_ineq}
\frac{(n^{-1/2}+x)^2}{n^{-1}+x^2}\le2.
\end{equation}
Using 
\eqref{eq:supp_gram_convergence} and \eqref{eq:supp_r}, we have
\begin{equation}
\label{eq:supp_r_bound}
\sup_{\|\bm{\beta}-\bm{\beta}_0\|\le\delta_n}
\frac{\|\bm{r}_n(\bm{\beta})\|}{b_n(\bm{\beta})}
\le\|\bm{\Gamma}_n-\bm{\Gamma}\|=o_p(1).
\end{equation}
Also, by \eqref{eq:supp_moment_order}, \eqref{eq:supp_r_bound}, and the identity $U_n(\bm{\beta})=\bm{e}_n+G\bm{d}+\bm{r}_n(\bm{\beta})$,
\begin{align}
\sup_{\|\bm{\beta}-\bm{\beta}_0\|\le\delta_n}
\frac{\|U_n(\bm{\beta})\|}{b_n(\bm{\beta})}
\le\|\sqrt{n}\,\bm{e}_n\|+\|G\|
+\sup_{\|\bm{\beta}-\bm{\beta}_0\|\le\delta_n}
\frac{\|\bm{r}_n(\bm{\beta})\|}{b_n(\bm{\beta})}
=O_p(1).
\label{eq:supp_U_bound}
\end{align}

We now bound each term in the decomposition \eqref{eq:supp_R_decomp}.
For $R_{1,n}(\bm{\beta})$,
\eqref{eq:supp_weight_local},
\eqref{eq:supp_R1}, \eqref{eq:supp_basic_ineq},
\eqref{eq:supp_U_bound}, and condition (iii) give
\begin{equation}
\begin{aligned}
\sup_{\|\bm{\beta}-\bm{\beta}_0\|\le\delta_n}
\frac{|R_{1,n}(\bm{\beta})|}{1+n\|\bm{d}\|^2}
&\le 2\eta
\sup_{\|\bm{\beta}-\bm{\beta}_0\|\le\delta_n}
\|W_n^\dagger(\bm{\beta})-W^\dagger\|\\
&\qquad\times
\left\{
\sup_{\|\bm{\beta}-\bm{\beta}_0\|\le\delta_n}
\frac{\|U_n(\bm{\beta})\|}{b_n(\bm{\beta})}
\right\}^{2}\\
&=o_p(1).
\end{aligned}
\label{eq:supp_R1_bound}
\end{equation}
At $\bm{\beta}=\bm{\beta}_0$, \eqref{eq:supp_weight_local}, \eqref{eq:supp_moment_order}, \eqref{eq:supp_R1} and condition (iii) give
\begin{align}
|R_{1,n}(\bm{\beta}_0)|
&\le\eta
\|W_n^\dagger(\bm{\beta}_0)-W^\dagger\|
\|\sqrt{n}\,\bm{e}_n\|^2
=o_p(1).
\label{eq:supp_R1_zero_bound}
\end{align}

For $R_{2,n}(\bm{\beta})$, the Cauchy--Schwarz inequality, \eqref{eq:supp_moment_order}, \eqref{eq:supp_R2}, \eqref{eq:supp_basic_ineq}, \eqref{eq:supp_r_bound} and condition (iii) yield
\begin{equation}
\begin{aligned}
&\sup_{\|\bm{\beta}-\bm{\beta}_0\|\le\delta_n}
\frac{|R_{2,n}(\bm{\beta})|}{1+n\|\bm{d}\|^2}
\\
&\le 2\eta\|W^\dagger\|\biggl[
2\left\{
\sup_{\|\bm{\beta}-\bm{\beta}_0\|\le\delta_n}
\frac{\|\bm{r}_n(\bm{\beta})\|}{b_n(\bm{\beta})}
\right\}
\bigl\{\|\sqrt{n}\,\bm{e}_n\|+\|G\|\bigr\} \\
& \qquad +
\left\{
\sup_{\|\bm{\beta}-\bm{\beta}_0\|\le\delta_n}
\frac{\|\bm{r}_n(\bm{\beta})\|}{b_n(\bm{\beta})}
\right\}^{2}\biggr]\\
&=o_p(1).
\end{aligned}
\label{eq:supp_R2_bound}
\end{equation}

For $R_{\eta,n}(\bm{\beta})$, using \eqref{eq:supp_moment_order}, \eqref{eq:supp_Reta}, condition (iii) and $x/(1+x^2)\le1/2$ for $x\ge0$ gives
\begin{align}
\sup_{\|\bm{\beta}-\bm{\beta}_0\|\le\delta_n}
\frac{|R_{\eta,n}(\bm{\beta})|}{1+n\|\bm{d}\|^2}
\le|\eta-\eta_0|\|W^\dagger\|
\bigl\{\|G\|\|\sqrt{n}\,\bm{e}_n\|+\|G\|^2\bigr\}
=o_p(1).
\label{eq:supp_Reta_bound}
\end{align}

Combining the bounds in \eqref{eq:supp_R1_bound}--\eqref{eq:supp_Reta_bound} with the decomposition \eqref{eq:supp_R_decomp} establishes \eqref{eq:supp_R_goal}, and hence verifies Assumption~4(iv).
\paragraph{Application of Theorem 1.}
The preceding arguments verify Assumptions 3 and 4 of \citet{supp:chernozhukov2003mcmc}.
Therefore, their Theorem~1 implies that the centered and scaled quasi-posterior density converges to the limiting normal density in the total variation of moments norm.
More explicitly, define
\[
\tilde{\bm{\beta}}_n
=\bm{\beta}_0+
\frac{1}{n}J(\bm{\beta}_0)^{-1}
\Delta_n(\bm{\beta}_0)
\]
and let $p_n^*$ denote the density of $\bm{u}=\sqrt{n}(\bm{\beta}-\tilde{\bm{\beta}}_n)$ under the generalized posterior.
The transformed parameter space is
\[
\mathcal{H}_n
=
\left\{
\sqrt{n}(\bm{\beta}-\tilde{\bm{\beta}}_n):
\bm{\beta}\in\Theta
\right\}.
\]
Since $\bm{\beta}_0$ is an interior point of $\Theta$ and $\tilde{\bm{\beta}}_n-\bm{\beta}_0=O_p(n^{-1/2})$ by \eqref{eq:supp_moment_order}, \eqref{eq:supp_Delta}, and \eqref{eq:supp_J}, $\mathcal{H}_n$ contains any fixed bounded subset of $\mathbb{R}^q$ with probability approaching one.
Consequently, the weighted normal probability outside $\mathcal{H}_n$ converges to zero.
Extending $p_n^*$ by zero outside $\mathcal{H}_n$, Theorem~1 of \citet{supp:chernozhukov2003mcmc} therefore yields, for any finite $r\ge0$,
\[
\int_{\mathbb{R}^q}(1+\|\bm{u}\|^r)
\left|
p_n^*(\bm{u})-
\varphi_{J(\bm{\beta}_0)^{-1}}(\bm{u})
\right|d\bm{u}
\xrightarrow{p}0,
\]
where $\varphi_{J(\bm{\beta}_0)^{-1}}$ is the density of $\mathcal{N}_q(\bm{0},J(\bm{\beta}_0)^{-1})$.
Thus, the generalized posterior is asymptotically normal around $\tilde{\bm{\beta}}_n$, with covariance $J(\bm{\beta}_0)^{-1}/n$ on the original parameter scale.

To identify the center, note that $G=-\bm{\Gamma}$ and \eqref{eq:supp_Delta}--\eqref{eq:supp_J} imply
\begin{align*}
\frac{1}{n}J(\bm{\beta}_0)^{-1}
\Delta_n(\bm{\beta}_0)
&=-(G^\top W^\dagger G)^{-1}G^\top W^\dagger
U_n(\bm{\beta}_0)\\
&=-G^{-1}U_n(\bm{\beta}_0)
=\bm{\Gamma}^{-1}U_n(\bm{\beta}_0).
\end{align*}
By \eqref{eq:supp_gram_convergence}, \eqref{eq:supp_moment_order},
and \eqref{eq:supp_root},
\begin{align*}
&\sqrt{n}\left\{
\hat{\bm{\beta}}-\bm{\beta}_0
-\frac{1}{n}J(\bm{\beta}_0)^{-1}
\Delta_n(\bm{\beta}_0)
\right\}\\*
&\qquad=
(\bm{\Gamma}_n^{-1}-\bm{\Gamma}^{-1})
\sqrt{n}\,U_n(\bm{\beta}_0)
=o_p(1).
\end{align*}
Thus,
\[
\bm{a}_n
=
\sqrt{n}(\hat{\bm{\beta}}-\tilde{\bm{\beta}}_n)
=o_p(1).
\]
The density of $\bm{h}=\sqrt{n}(\bm{\beta}-\hat{\bm{\beta}}) =\bm{u}-\bm{a}_n$ is therefore $p_n^*(\bm{h}+\bm{a}_n)$.
Since $\bm{a}_n=o_p(1)$, continuity of translation in the weighted $L^1$ norm implies that this shift preserves convergence in the total variation of moments norm.
Finally, since $G=-\bm{\Gamma}$ is symmetric,
\begin{align*}
J(\bm{\beta}_0)^{-1}
&=\frac{1}{2\eta_0}
(G^\top W^\dagger G)^{-1}\\
&=\frac{1}{2\eta_0}
\bm{\Gamma}^{-1}(W^\dagger)^{-1}\bm{\Gamma}^{-1}\\
&=\frac{1}{2\eta_0}
\{\mathrm{E}[\bm{Z}\bm{Z}^\top]\}^{-1}
(W^\dagger)^{-1}
\{\mathrm{E}[\bm{Z}\bm{Z}^\top]\}^{-1}.
\end{align*}
It follows that the generalized posterior distribution of $\bm{h}=\sqrt{n}(\bm{\beta}-\hat{\bm{\beta}})$ converges, in the total variation of moments norm, to
\begin{equation*}
\mathcal{N}\!\left(
\bm{0},
\frac{1}{2\eta_0}
\{\mathrm{E}[\bm{Z}\bm{Z}^\top]\}^{-1}
(W^\dagger)^{-1}
\{\mathrm{E}[\bm{Z}\bm{Z}^\top]\}^{-1}
\right).
\end{equation*}
This completes the proof.\hfill$\square$

\setcounter{equation}{0}

\section{Verification of the weighting matrix conditions}
\label{sec:supp_weight_verification}

We verify condition (v) of \ref{sec:supp_proof_theorem1} for the weighting matrices used in Bayesian GMM and the proposed method.
We retain the notation and conditions (i), (ii), and (iv) from that appendix.
We also verify condition (iii) for both methods to establish the applicability of Theorem~1.

\subsection{Notation and additional regularity conditions}

For $\bm{\beta}\in\Theta$, define
\begin{equation*}
\Sigma_n(\bm{\beta})
=\frac{1}{n}\sum_{i=1}^{n}
\bm{Z}_i\bm{Z}_i^\top
\bigl(\hat{\theta}_{n,i}-\bm{\beta}^\top\bm{Z}_i\bigr)^2
-U_n(\bm{\beta})U_n(\bm{\beta})^\top.
\end{equation*}
Let $W_n(\bm{\beta})$ and $W_n^*(\bm{\beta})$ denote the weighting matrices for Bayesian GMM and the proposed method, respectively. 
These matrices and the scale component $c_n(\bm{\beta})$ are given by
\begin{equation}
\label{eq:supp_weights_definitions}
\begin{aligned}
W_n(\bm{\beta})
&=\{\Sigma_n(\bm{\beta})\}^{-1},\\
c_n(\bm{\beta})
&=[\det\{W_n(\bm{\beta})\}]^{1/q},\\
W_n^*(\bm{\beta})
&=\frac{W_n(\bm{\beta})}{c_n(\bm{\beta})}
=\frac{W_n(\bm{\beta})}
{[\det\{W_n(\bm{\beta})\}]^{1/q}}.
\end{aligned}
\end{equation}

At the estimating-equation solution $\hat{\bm{\beta}}$, we have $U_n(\hat{\bm{\beta}})=\bm{0}$. 
Thus,
\[
\Sigma_n(\hat{\bm{\beta}})
=\frac{1}{n}\sum_{i=1}^{n}\bm{Z}_i\bm{Z}_i^\top
\bigl(\hat{\theta}_{n,i}-\hat{\bm{\beta}}^\top\bm{Z}_i\bigr)^2
=\hat{\Sigma}_n^{\mathrm{HW}},
\]
where $\hat{\Sigma}_n^{\mathrm{HW}}$ denotes the Huber--White estimator based on pseudo-observations.
For the identity link model,
$\mu(\bm{\beta};\bm{Z})=\bm{\beta}^\top\bm{Z}$ and $A(\bm{\beta};\bm{Z})=\bm{Z}$ in the notation of \citet{supp:mack2025inference}.
Both functions are continuous in $\bm{\beta}$, and the dominated square-integrability requirements of their Theorem~4 follow from the fourth-moment condition on $\bm{Z}$ in condition (iv) of \ref{sec:supp_proof_theorem1}.
Moreover, $\hat{\bm{\beta}}$ is consistent as shown in Appendix~A.
Therefore, their Theorem~4 yields
\begin{equation}
\label{eq:supp_weights_cov_limit}
\Sigma_n(\hat{\bm{\beta}})\xrightarrow{p}\widetilde{\Sigma},
\end{equation}
where $\widetilde{\Sigma}$ is the probability limit of the Huber--White estimator.

To verify condition (v) for the weighting matrices $W_n(\bm{\beta})$ and $W_n^*(\bm{\beta})$ used in Bayesian GMM and the proposed method, respectively, we impose the following additional regularity conditions.

\begin{enumerate}
\item[(v--a)] The matrix \(\widetilde{\Sigma}\) is positive
definite.

\item[(v--b)] For any \(\varepsilon>0\) such that
\(\Theta_\varepsilon
=\{\bm{\beta}\in\Theta:\|\bm{\beta}-\bm{\beta}_0\|\ge\varepsilon\}\)
is nonempty, there exist constants \(0<a_\varepsilon<b_\varepsilon<\infty\) such that
\begin{equation*}
P\!\left\{
\inf_{\bm{\beta}\in\Theta_\varepsilon}
\lambda_{\min}\{\Sigma_n(\bm{\beta})\}>a_\varepsilon,
\quad
\sup_{\bm{\beta}\in\Theta_\varepsilon}
\lambda_{\max}\{\Sigma_n(\bm{\beta})\}\le b_\varepsilon
\right\}\longrightarrow1.
\end{equation*}

\item[(v--c)] The pseudo-observations satisfy
\begin{equation*}
\frac{1}{n}\sum_{i=1}^{n}
\|\bm{Z}_i\|^2\hat{\theta}_{n,i}^{\,2}=O_p(1).
\end{equation*}
\end{enumerate}

\subsection{Verification of condition (v)}
\label{subsec:supp_weights_verification}

\noindent\textit{Proof.}\enspace
We first establish a local uniform convergence result common to both weighting matrices.

\paragraph{Local uniform convergence of $\Sigma_n(\bm{\beta})$.}
Let $\delta_n>0$ be an arbitrary deterministic sequence with $\delta_n\to0$. All suprema subject to $\|\bm{\beta}-\bm{\beta}_0\|\le\delta_n$ are taken over $\bm{\beta}\in\Theta$.
By the law of large numbers and condition (iv),
\begin{equation}
\label{eq:supp_weights_B_bound}
B_n=\frac{1}{n}\sum_{i=1}^{n}\|\bm{Z}_i\|^4=O_p(1).
\end{equation}
Write \(\bm{d}=\bm{\beta}-\bm{\beta}_0\) and \(e_{n,i}=\hat{\theta}_{n,i}-\bm{\beta}_0^\top\bm{Z}_i\).
Using \(\hat{\theta}_{n,i}-\bm{\beta}^\top\bm{Z}_i =e_{n,i}-\bm{Z}_i^\top\bm{d}\), we obtain
\begin{equation}
\begin{aligned}
\Sigma_n(\bm{\beta})-\Sigma_n(\bm{\beta}_0)
={}&\frac{1}{n}\sum_{i=1}^{n}
\bm{Z}_i\bm{Z}_i^\top
\left\{-2e_{n,i}\bm{Z}_i^\top\bm{d}
+(\bm{Z}_i^\top\bm{d})^2\right\}\\
&-\left\{U_n(\bm{\beta})U_n(\bm{\beta})^\top
-U_n(\bm{\beta}_0)U_n(\bm{\beta}_0)^\top\right\}.
\end{aligned}
\label{eq:supp_weights_cov_difference}
\end{equation}
By the Cauchy--Schwarz inequality, condition (v--c), and
\eqref{eq:supp_weights_B_bound},
\begin{equation}
\begin{aligned}
K_n
&=\frac{1}{n}\sum_{i=1}^{n}\|\bm{Z}_i\|^3|e_{n,i}|
\\
&\le\left\{\frac{1}{n}\sum_{i=1}^{n}
\|\bm{Z}_i\|^2\hat{\theta}_{n,i}^{\,2}\right\}^{1/2}
\left\{\frac{1}{n}\sum_{i=1}^{n}\|\bm{Z}_i\|^4\right\}^{1/2}
+\|\bm{\beta}_0\|B_n
\\
&=O_p(1).
\end{aligned}
\label{eq:supp_weights_K_bound}
\end{equation}
For any vectors \(\bm{u}\) and \(\bm{v}\), \(\|\bm{u}\bm{u}^\top-\bm{v}\bm{v}^\top\| \le\|\bm{u}-\bm{v}\|(\|\bm{u}\|+\|\bm{v}\|)\).
Consequently, equations \eqref{eq:supp_Un_linear} and
\eqref{eq:supp_weights_cov_difference} yield
\begin{equation}
\begin{aligned}
\|\Sigma_n(\bm{\beta})-\Sigma_n(\bm{\beta}_0)\|
\le{}&2\|\bm{d}\|K_n+\|\bm{d}\|^2B_n
\\
&+\|\bm{\Gamma}_n\|\|\bm{d}\|
\left\{2\|U_n(\bm{\beta}_0)\|+\|\bm{\Gamma}_n\|\|\bm{d}\|\right\}.
\end{aligned}
\label{eq:supp_weights_cov_bound}
\end{equation}
It follows from \eqref{eq:supp_gram_convergence}, \eqref{eq:supp_moment_order}, \eqref{eq:supp_weights_B_bound}, \eqref{eq:supp_weights_K_bound}, and \eqref{eq:supp_weights_cov_bound} that for any deterministic sequence \(\delta_n>0\) with \(\delta_n\to0\),
\begin{equation}
\begin{aligned}
&\sup_{\|\bm{\beta}-\bm{\beta}_0\|\le\delta_n}
\|\Sigma_n(\bm{\beta})-\Sigma_n(\bm{\beta}_0)\|
\\
&\quad\le 2\delta_n K_n+\delta_n^2B_n
+\delta_n\|\bm{\Gamma}_n\|\left\{2\|U_n(\bm{\beta}_0)\|
+\delta_n\|\bm{\Gamma}_n\|\right\}
=o_p(1).
\end{aligned}
\label{eq:supp_weights_local_equi_sigma}
\end{equation}

By \eqref{eq:supp_gram_convergence}, \eqref{eq:supp_moment_order}, and \eqref{eq:supp_root}, \(\hat{\bm{\beta}}-\bm{\beta}_0=O_p(n^{-1/2})\).
Since $n^{1/2}\delta_n\to\infty$ for $\delta_n=n^{-1/4}$, we have $P\{\|\hat{\bm{\beta}}-\bm{\beta}_0\|\le\delta_n\}\to1$.
Applying \eqref{eq:supp_weights_local_equi_sigma} with this choice of $\delta_n$ gives
\begin{equation*}
\|\Sigma_n(\hat{\bm{\beta}})-\Sigma_n(\bm{\beta}_0)\|
=o_p(1).
\end{equation*}
Together with \eqref{eq:supp_weights_cov_limit}, this implies
\begin{equation}
\label{eq:supp_weights_sigma0_limit}
\Sigma_n(\bm{\beta}_0)\xrightarrow{p}\widetilde{\Sigma}.
\end{equation}
Applying the triangle inequality to \eqref{eq:supp_weights_local_equi_sigma} and \eqref{eq:supp_weights_sigma0_limit}, we obtain, for any deterministic sequence $\delta_n>0$ with $\delta_n\to0$,
\begin{equation}
\label{eq:supp_weights_sigma_local_limit}
\sup_{\|\bm{\beta}-\bm{\beta}_0\|\le\delta_n}
\|\Sigma_n(\bm{\beta})-\widetilde{\Sigma}\|
=o_p(1).
\end{equation}

We next verify that the inverse matrices in \eqref{eq:supp_weights_definitions} are well defined throughout $\Theta$ with probability approaching one.
Fix any $\gamma>0$.
By \eqref{eq:supp_gram_convergence}, \eqref{eq:supp_weights_B_bound}, and \eqref{eq:supp_weights_K_bound}, there exists a finite constant $M_\gamma>0$ such that the event
\[
E_{n,\gamma}
=
\left\{
\|\bm{\Gamma}_n\|\le M_\gamma,\;
B_n\le M_\gamma,\;
K_n\le M_\gamma
\right\}
\]
satisfies
\[
\liminf_{n\to\infty}P(E_{n,\gamma})\ge 1-\gamma.
\]
Let $m=\lambda_{\min}(\widetilde{\Sigma})>0$ by condition (v--a).
By \eqref{eq:supp_moment_order} and \eqref{eq:supp_weights_sigma0_limit}, we have $\|U_n(\bm{\beta}_0)\|=o_p(1)$ and $\Sigma_n(\bm{\beta}_0)\xrightarrow{p}\widetilde{\Sigma}$.
Thus, the event
\[
F_n=
\left\{
\|U_n(\bm{\beta}_0)\|\le 1,\;
\|\Sigma_n(\bm{\beta}_0)-\widetilde{\Sigma}\|
\le \frac{m}{4}
\right\}
\]
satisfies $P(F_n)\to1$.
Consequently,
\[
\liminf_{n\to\infty}
P(E_{n,\gamma}\cap F_n)\ge 1-\gamma.
\]
On the event $E_{n,\gamma}\cap F_n$, \eqref{eq:supp_weights_cov_bound} gives, for any fixed $r>0$,
\[
\sup_{\|\bm{\beta}-\bm{\beta}_0\|\le r}
\|\Sigma_n(\bm{\beta})-\Sigma_n(\bm{\beta}_0)\|
\le 4M_\gamma r+(M_\gamma+M_\gamma^2)r^2.
\]
Choose a fixed radius $r_\gamma>0$ sufficiently small that
\[
4M_\gamma r_\gamma
+(M_\gamma+M_\gamma^2)r_\gamma^2
\le \frac{m}{4}.
\]
By the triangle inequality and Weyl's inequality, on the event $E_{n,\gamma}\cap F_n$,
\[
\begin{aligned}
\inf_{\|\bm{\beta}-\bm{\beta}_0\|\le r_\gamma}
\lambda_{\min}\{\Sigma_n(\bm{\beta})\}
&\ge
m-
\sup_{\|\bm{\beta}-\bm{\beta}_0\|\le r_\gamma}
\|\Sigma_n(\bm{\beta})-\widetilde{\Sigma}\|\\
&\ge m-\frac{m}{4}-\frac{m}{4}\\
&=\frac{m}{2}>0.
\end{aligned}
\]
Consequently,
\[
\liminf_{n\to\infty}
P\left\{
\inf_{\|\bm{\beta}-\bm{\beta}_0\|\le r_\gamma}
\lambda_{\min}\{\Sigma_n(\bm{\beta})\}>0
\right\}
\ge 1-\gamma.
\]
Let $\Theta_{r_\gamma}
=\{\bm{\beta}\in\Theta:
\|\bm{\beta}-\bm{\beta}_0\|\ge r_\gamma\}$.
If $\Theta_{r_\gamma}$ is nonempty, condition (v--b) gives positive definiteness throughout $\Theta_{r_\gamma}$ with probability approaching one.
Combining these results yields
\[
\liminf_{n\to\infty}
P\left\{
\Sigma_n(\bm{\beta})\text{ is positive definite
for all }\bm{\beta}\in\Theta
\right\}
\ge 1-\gamma.
\]
Since $\gamma$ is arbitrary, $\Sigma_n(\bm{\beta})$ is positive definite for all $\bm{\beta}\in\Theta$ with probability approaching one.

\paragraph{Bayesian GMM weighting matrix.}
We verify condition (v) for $W_n(\bm{\beta})=\{\Sigma_n(\bm{\beta})\}^{-1}$.

\par\medskip\noindent\textit{Uniform positive definiteness away from $\bm{\beta}_0$.}\enspace
For any \(\varepsilon>0\) with \(\Theta_\varepsilon\ne\varnothing\), condition (v--b) implies, with probability approaching one, that \(\Sigma_n(\bm{\beta})\) is positive definite for all \(\bm{\beta}\in\Theta_\varepsilon\) and
\begin{align*}
\inf_{\bm{\beta}\in\Theta_\varepsilon}
\lambda_{\min}\{W_n(\bm{\beta})\}
=\inf_{\bm{\beta}\in\Theta_\varepsilon}
\frac{1}{\lambda_{\max}\{\Sigma_n(\bm{\beta})\}}
\ge\frac{1}{b_\varepsilon}>0.
\end{align*}
Thus, the first requirement of condition (v), \eqref{eq:supp_weight_global}, is satisfied.

\par\medskip\noindent\textit{Local uniform convergence.}\enspace
Set \(W=\widetilde{\Sigma}^{-1}\), which is positive definite by condition (v--a). Equation \eqref{eq:supp_weights_sigma_local_limit} and the positivity of
\(\widetilde{\Sigma}\) imply that, with probability approaching one,
\begin{equation*}
\inf_{\|\bm{\beta}-\bm{\beta}_0\|\le\delta_n}
\lambda_{\min}\{\Sigma_n(\bm{\beta})\}
\ge\frac{1}{2}\lambda_{\min}(\widetilde{\Sigma}),
\qquad
\sup_{\|\bm{\beta}-\bm{\beta}_0\|\le\delta_n}
\|W_n(\bm{\beta})\|
\le\frac{2}{\lambda_{\min}(\widetilde{\Sigma})}.
\end{equation*}
Using the identity
\begin{equation*}
W_n(\bm{\beta})-W
= W_n(\bm{\beta})
\{\widetilde{\Sigma}-\Sigma_n(\bm{\beta})\}W,
\end{equation*}
together with the above bound and \eqref{eq:supp_weights_sigma_local_limit}, we have
\begin{align}
\sup_{\|\bm{\beta}-\bm{\beta}_0\|\le\delta_n}
\|W_n(\bm{\beta})-W\|
\le\frac{2\|W\|}{\lambda_{\min}(\widetilde{\Sigma})}
\sup_{\|\bm{\beta}-\bm{\beta}_0\|\le\delta_n}
\|\Sigma_n(\bm{\beta})-\widetilde{\Sigma}\|
=o_p(1).
\label{eq:supp_weights_bgmm_local}
\end{align}
Hence the second requirement of condition (v), \eqref{eq:supp_weight_local}, holds with \(W^\dagger=W=\widetilde{\Sigma}^{-1}\).
\paragraph{Normalized weighting matrix for the proposed method.}
Write
\begin{equation*}
W^*=\frac{W}{[\det(W)]^{1/q}},
\qquad W=\widetilde{\Sigma}^{-1}.
\end{equation*}
Since \(W\) is positive definite, \(W^*\) is also positive definite.
We establish both requirements of condition (v) for \(W_n^*(\bm{\beta})\).

\par\medskip\noindent\textit{Uniform positive definiteness away from $\bm{\beta}_0$.}\enspace
For any \(\varepsilon>0\) with \(\Theta_\varepsilon\ne\varnothing\),
condition (v--b) implies that the eigenvalues of \(\Sigma_n(\bm{\beta})\) lie in
\((a_\varepsilon,b_\varepsilon]\), uniformly over \(\Theta_\varepsilon\), with probability approaching one.
Consequently, on the same event,
\begin{equation*}
\frac{1}{b_\varepsilon}
\le\lambda_{\min}\{W_n(\bm{\beta})\}
\le\lambda_{\max}\{W_n(\bm{\beta})\}
<\frac{1}{a_\varepsilon},
\qquad \bm{\beta}\in\Theta_\varepsilon.
\end{equation*}
For a positive-definite \(q\times q\) matrix \(M\), the geometric mean of its eigenvalues is no greater than its largest eigenvalue, so \([\det(M)]^{1/q}\le\lambda_{\max}(M)\).
It follows that
\begin{align*}
\inf_{\bm{\beta}\in\Theta_\varepsilon}
\lambda_{\min}\{W_n^*(\bm{\beta})\}
&=\inf_{\bm{\beta}\in\Theta_\varepsilon}
\frac{\lambda_{\min}\{W_n(\bm{\beta})\}}
{[\det\{W_n(\bm{\beta})\}]^{1/q}}
\\
&\ge\frac{
\inf_{\bm{\beta}\in\Theta_\varepsilon}
\lambda_{\min}\{W_n(\bm{\beta})\}}
{\sup_{\bm{\beta}\in\Theta_\varepsilon}
\lambda_{\max}\{W_n(\bm{\beta})\}}
\\
&\ge\frac{a_\varepsilon}{b_\varepsilon}>0.
\end{align*}
This proves \eqref{eq:supp_weight_global} for the normalized weighting matrix.

\par\medskip\noindent\textit{Local uniform convergence.}\enspace
Let $c=[\det(W)]^{1/q}>0$ and recall $c_n(\bm{\beta})$ from \eqref{eq:supp_weights_definitions}.
By \eqref{eq:supp_weights_bgmm_local},
\begin{equation}
\label{eq:supp_weights_W_bounded}
\sup_{\|\bm{\beta}-\bm{\beta}_0\|\le\delta_n}
\|W_n(\bm{\beta})\|=O_p(1).
\end{equation}
For \(q\times q\) matrices \(M\) and \(N\), the determinant inequality
\begin{equation*}
|\det(M)-\det(N)|
\le q\{\max(\|M\|,\|N\|)\}^{q-1}\|M-N\|
\end{equation*}
combines with \eqref{eq:supp_weights_bgmm_local} and \eqref{eq:supp_weights_W_bounded} to give
\begin{equation}
\begin{aligned}
&\sup_{\|\bm{\beta}-\bm{\beta}_0\|\le\delta_n}
\bigl|\det\{W_n(\bm{\beta})\}-\det(W)\bigr|
\\*
&\le q\left\{\max\!\left(
\sup_{\|\bm{\beta}-\bm{\beta}_0\|\le\delta_n}
\|W_n(\bm{\beta})\|,\|W\|\right)\right\}^{q-1}
\sup_{\|\bm{\beta}-\bm{\beta}_0\|\le\delta_n}
\|W_n(\bm{\beta})-W\|\\*
&=o_p(1).
\end{aligned}
\label{eq:supp_weights_det_convergence}
\end{equation}
By continuity of \(x\mapsto x^{1/q}\) at \(\det(W)>0\), \eqref{eq:supp_weights_det_convergence} implies
\begin{equation*}
\sup_{\|\bm{\beta}-\bm{\beta}_0\|\le\delta_n}
|c_n(\bm{\beta})-c|=o_p(1).
\end{equation*}
Since \(c>0\), it follows that
\begin{equation}
\label{eq:supp_weights_inv_c_convergence}
\sup_{\|\bm{\beta}-\bm{\beta}_0\|\le\delta_n}
\left|\frac{1}{c_n(\bm{\beta})}-\frac{1}{c}\right|=o_p(1),
\qquad
\sup_{\|\bm{\beta}-\bm{\beta}_0\|\le\delta_n}
\frac{1}{c_n(\bm{\beta})}=O_p(1).
\end{equation}
Finally,
\begin{equation*}
W_n^*(\bm{\beta})-W^*
=\frac{W_n(\bm{\beta})-W}{c_n(\bm{\beta})}
+W\left\{\frac{1}{c_n(\bm{\beta})}-\frac{1}{c}\right\}.
\end{equation*}
Therefore, using \eqref{eq:supp_weights_bgmm_local} and \eqref{eq:supp_weights_inv_c_convergence},
\begin{align*}
\sup_{\|\bm{\beta}-\bm{\beta}_0\|\le\delta_n}
\|W_n^*(\bm{\beta})-W^*\|
&\le
\left\{\sup_{\|\bm{\beta}-\bm{\beta}_0\|\le\delta_n}
\frac{1}{c_n(\bm{\beta})}\right\}
\left\{\sup_{\|\bm{\beta}-\bm{\beta}_0\|\le\delta_n}
\|W_n(\bm{\beta})-W\|\right\}
\\
&\qquad+\|W\|
\sup_{\|\bm{\beta}-\bm{\beta}_0\|\le\delta_n}
\left|\frac{1}{c_n(\bm{\beta})}-\frac{1}{c}\right|
=o_p(1).
\end{align*}
Thus \eqref{eq:supp_weight_local} holds with \(W^\dagger=W^*\).
\hfill$\square$

\subsection{Implications for Theorem 1}
\label{subsec:supp_weights_implications}
Under conditions (i), (ii), and (iv) of \ref{sec:supp_proof_theorem1} and the additional conditions (v--a)--(v--c), both \(W_n(\bm{\beta})\) and \(W_n^*(\bm{\beta})\) satisfy condition (v).
For Bayesian GMM, condition (iii) is satisfied with $\eta=1/2$. For the proposed method, the learning rate is
\begin{equation*}
\eta^*
=\frac{c_n(\hat{\bm{\beta}})}{2}
=\frac{[\det\{W_n(\hat{\bm{\beta}})\}]^{1/q}}{2}.
\end{equation*}
By \eqref{eq:supp_weights_definitions}, \eqref{eq:supp_weights_cov_limit}, and the continuous mapping theorem,
\begin{equation*}
\eta^*\xrightarrow{p}\eta_0^*
=\frac{[\det(W)]^{1/q}}{2}>0.
\end{equation*}
Thus, condition (iii) is also satisfied for the proposed method, and Theorem~1 applies to both methods.
For Bayesian GMM, the covariance matrix in Theorem~1 is
\begin{equation*}
\frac{1}{2(1/2)}\bm{\Gamma}^{-1}W^{-1}\bm{\Gamma}^{-1}
=\bm{\Gamma}^{-1}\widetilde{\Sigma}\bm{\Gamma}^{-1}.
\end{equation*}
For the proposed method, since \(W^*=W/[\det(W)]^{1/q}\),
\begin{align*}
\frac{1}{2\eta_0^*}\bm{\Gamma}^{-1}(W^*)^{-1}\bm{\Gamma}^{-1}
&=\frac{1}{[\det(W)]^{1/q}}
\bm{\Gamma}^{-1}[\det(W)]^{1/q}W^{-1}\bm{\Gamma}^{-1}
\\
&=\bm{\Gamma}^{-1}\widetilde{\Sigma}\bm{\Gamma}^{-1}.
\end{align*}
Therefore, Bayesian GMM and the proposed method have the same limiting distribution for the centered and scaled generalized posterior. 
The same limiting covariance is obtained with the df-corrected learning rate \(\eta^*_{\mathrm{df}}=(n-q-2)\eta^*/n\) for fixed $q$ and $n>q+2$, because $\eta^*_{\mathrm{df}}/\eta^*=1-(q+2)/n\to1$.

\clearpage
\section{Additional tables in the simulation study}

\begin{table}[htbp]
\centering
\caption{Numbers of retained simulation replicates for Bayesian GMM}
\label{tab:sim_valid}
\begin{threeparttable}
\small
\begin{tabular}{@{}llrrrr@{}}
\toprule
Scenario & $n$ & $p=0$ & $p=1$ & $p=2$ & $p=3$ \\
\midrule
$1$ & $30$ & $100{,}000$ & $99{,}740$ & $99{,}032$ & $99{,}874$ \\
 & $50$ & $100{,}000$ & $99{,}882$ & $94{,}406$ & $85{,}461$ \\
 & $70$ & $100{,}000$ & $99{,}945$ & $96{,}650$ & $56{,}969$ \\
 & $100$ & $100{,}000$ & $99{,}965$ & $99{,}422$ & $89{,}844$ \\
 & $150$ & $100{,}000$ & $99{,}969$ & $99{,}817$ & $98{,}311$ \\
\midrule
$2$ & $30$ & $100{,}000$ & $99{,}685$ & $98{,}547$ & $99{,}856$ \\
 & $50$ & $100{,}000$ & $99{,}866$ & $91{,}431$ & $82{,}453$ \\
 & $70$ & $100{,}000$ & $99{,}909$ & $94{,}879$ & $46{,}337$ \\
 & $100$ & $100{,}000$ & $99{,}953$ & $99{,}143$ & $86{,}347$ \\
 & $150$ & $100{,}000$ & $99{,}963$ & $99{,}757$ & $97{,}685$ \\
\bottomrule
\end{tabular}
\end{threeparttable}
\end{table}

\begin{table}[htbp]
\centering
\caption{Average bias of the estimated
difference in restricted mean survival time (dRMST)
in the simulation study
(Scenario $1$: early treatment effect)}
\label{tab:sim_s1_bias}
\begin{threeparttable}
\small
\setlength{\tabcolsep}{5pt}
\begin{tabular}{@{}rrccccc@{}}
\toprule
\multirow{2}{*}{$n$} & \multirow{2}{*}{$p$}
& \multicolumn{2}{c}{GEE} & \multirow{2}{*}{\shortstack{Bayesian\\GMM}}
& \multicolumn{2}{c}{Proposed} \\
\cmidrule(lr){3-4}\cmidrule(lr){6-7}
& & Huber--White & HC3 & & Uncorrected & df-corrected \\
\midrule
$30$ & $0$ & $-0.014$ & $-0.014$ & $-0.027$ & $-0.025$ & $-0.027$ \\
 & $1$ & $-0.011$ & $-0.011$ & $-0.129$ & $-0.020$ & $-0.021$ \\
 & $2$ & $-0.009$ & $-0.009$ & $-0.448$ & $-0.016$ & $-0.018$ \\
 & $3$ & $-0.009$ & $-0.009$ & $-0.644$ & $-0.015$ & $-0.017$ \\
\midrule
$50$ & $0$ & $0.000$ & $0.000$ & $-0.008$ & $-0.007$ & $-0.008$ \\
 & $1$ & $0.000$ & $0.000$ & $-0.017$ & $-0.005$ & $-0.006$ \\
 & $2$ & $0.000$ & $0.000$ & $-0.131$ & $-0.004$ & $-0.004$ \\
 & $3$ & $0.002$ & $0.002$ & $-0.459$ & $-0.001$ & $-0.002$ \\
\midrule
$70$ & $0$ & $0.000$ & $0.000$ & $-0.005$ & $-0.005$ & $-0.005$ \\
 & $1$ & $0.001$ & $0.001$ & $-0.004$ & $-0.003$ & $-0.003$ \\
 & $2$ & $0.002$ & $0.002$ & $-0.019$ & $-0.001$ & $-0.001$ \\
 & $3$ & $0.002$ & $0.002$ & $-0.149$ & $0.000$ & $0.000$ \\
\midrule
$100$ & $0$ & $0.000$ & $0.000$ & $-0.004$ & $-0.003$ & $-0.004$ \\
 & $1$ & $-0.001$ & $-0.001$ & $-0.004$ & $-0.004$ & $-0.004$ \\
 & $2$ & $0.000$ & $0.000$ & $-0.003$ & $-0.002$ & $-0.002$ \\
 & $3$ & $0.000$ & $0.000$ & $-0.011$ & $-0.001$ & $-0.001$ \\
\midrule
$150$ & $0$ & $0.000$ & $0.000$ & $-0.003$ & $-0.003$ & $-0.003$ \\
 & $1$ & $0.001$ & $0.001$ & $-0.002$ & $-0.001$ & $-0.001$ \\
 & $2$ & $0.001$ & $0.001$ & $-0.001$ & $0.000$ & $0.000$ \\
 & $3$ & $0.001$ & $0.001$ & $-0.002$ & $0.000$ & $0.000$ \\
\bottomrule
\end{tabular}
\end{threeparttable}
\end{table}

\begin{table}[htbp]
\centering
\caption{Average bias of the estimated
difference in restricted mean survival time (dRMST)
in the simulation study
(Scenario $2$: delayed treatment effect)}
\label{tab:sim_s2_bias}
\begin{threeparttable}
\small
\setlength{\tabcolsep}{5pt}
\begin{tabular}{@{}rrccccc@{}}
\toprule
\multirow{2}{*}{$n$} & \multirow{2}{*}{$p$}
& \multicolumn{2}{c}{GEE} & \multirow{2}{*}{\shortstack{Bayesian\\GMM}}
& \multicolumn{2}{c}{Proposed} \\
\cmidrule(lr){3-4}\cmidrule(lr){6-7}
& & Huber--White & HC3 & & Uncorrected & df-corrected \\
\midrule
$30$ & $0$ & $0.020$ & $0.020$ & $0.015$ & $0.016$ & $0.015$ \\
 & $1$ & $0.021$ & $0.021$ & $-0.020$ & $0.021$ & $0.021$ \\
 & $2$ & $0.025$ & $0.025$ & $-0.150$ & $0.028$ & $0.028$ \\
 & $3$ & $0.027$ & $0.027$ & $-0.236$ & $0.033$ & $0.034$ \\
\midrule
$50$ & $0$ & $0.005$ & $0.005$ & $0.001$ & $0.002$ & $0.002$ \\
 & $1$ & $0.006$ & $0.006$ & $0.007$ & $0.007$ & $0.006$ \\
 & $2$ & $0.008$ & $0.008$ & $-0.024$ & $0.010$ & $0.010$ \\
 & $3$ & $0.010$ & $0.010$ & $-0.127$ & $0.015$ & $0.015$ \\
\midrule
$70$ & $0$ & $0.003$ & $0.003$ & $0.001$ & $0.001$ & $0.001$ \\
 & $1$ & $0.005$ & $0.005$ & $0.007$ & $0.005$ & $0.005$ \\
 & $2$ & $0.006$ & $0.006$ & $0.006$ & $0.008$ & $0.008$ \\
 & $3$ & $0.007$ & $0.007$ & $-0.031$ & $0.011$ & $0.011$ \\
\midrule
$100$ & $0$ & $0.003$ & $0.003$ & $0.002$ & $0.002$ & $0.002$ \\
 & $1$ & $0.004$ & $0.004$ & $0.005$ & $0.004$ & $0.004$ \\
 & $2$ & $0.004$ & $0.004$ & $0.008$ & $0.005$ & $0.005$ \\
 & $3$ & $0.004$ & $0.004$ & $0.009$ & $0.007$ & $0.007$ \\
\midrule
$150$ & $0$ & $0.000$ & $0.000$ & $-0.001$ & $-0.001$ & $-0.001$ \\
 & $1$ & $0.000$ & $0.000$ & $0.001$ & $0.000$ & $0.000$ \\
 & $2$ & $0.002$ & $0.002$ & $0.004$ & $0.002$ & $0.002$ \\
 & $3$ & $0.003$ & $0.003$ & $0.007$ & $0.005$ & $0.005$ \\
\bottomrule
\end{tabular}
\end{threeparttable}
\end{table}

\begin{table}[htbp]
\centering
\caption{Root mean squared error (RMSE) of the estimated
difference in restricted mean survival time (dRMST)
in the simulation study
(Scenario $1$: early treatment effect)}
\label{tab:sim_s1_rmse}
\begin{threeparttable}
\small
\setlength{\tabcolsep}{5pt}
\begin{tabular}{@{}rrccccc@{}}
\toprule
\multirow{2}{*}{$n$} & \multirow{2}{*}{$p$}
& \multicolumn{2}{c}{GEE} & \multirow{2}{*}{\shortstack{Bayesian\\GMM}}
& \multicolumn{2}{c}{Proposed} \\
\cmidrule(lr){3-4}\cmidrule(lr){6-7}
& & Huber--White & HC3 & & Uncorrected & df-corrected \\
\midrule
$30$ & $0$ & $1.475$ & $1.475$ & $1.441$ & $1.446$ & $1.441$ \\
 & $1$ & $1.467$ & $1.467$ & $1.443$ & $1.446$ & $1.441$ \\
 & $2$ & $1.455$ & $1.455$ & $1.429$ & $1.440$ & $1.436$ \\
 & $3$ & $1.445$ & $1.445$ & $1.255$ & $1.435$ & $1.429$ \\
\midrule
$50$ & $0$ & $1.134$ & $1.134$ & $1.119$ & $1.120$ & $1.119$ \\
 & $1$ & $1.118$ & $1.118$ & $1.114$ & $1.108$ & $1.107$ \\
 & $2$ & $1.100$ & $1.100$ & $1.175$ & $1.094$ & $1.093$ \\
 & $3$ & $1.081$ & $1.081$ & $1.436$ & $1.078$ & $1.077$ \\
\midrule
$70$ & $0$ & $0.955$ & $0.955$ & $0.946$ & $0.946$ & $0.946$ \\
 & $1$ & $0.936$ & $0.936$ & $0.932$ & $0.930$ & $0.930$ \\
 & $2$ & $0.917$ & $0.917$ & $0.925$ & $0.913$ & $0.913$ \\
 & $3$ & $0.897$ & $0.897$ & $1.064$ & $0.895$ & $0.895$ \\
\midrule
$100$ & $0$ & $0.802$ & $0.802$ & $0.796$ & $0.797$ & $0.796$ \\
 & $1$ & $0.784$ & $0.784$ & $0.782$ & $0.781$ & $0.781$ \\
 & $2$ & $0.766$ & $0.766$ & $0.767$ & $0.764$ & $0.764$ \\
 & $3$ & $0.748$ & $0.748$ & $0.762$ & $0.747$ & $0.747$ \\
\midrule
$150$ & $0$ & $0.651$ & $0.651$ & $0.649$ & $0.649$ & $0.649$ \\
 & $1$ & $0.636$ & $0.636$ & $0.634$ & $0.634$ & $0.634$ \\
 & $2$ & $0.621$ & $0.621$ & $0.620$ & $0.619$ & $0.619$ \\
 & $3$ & $0.604$ & $0.604$ & $0.612$ & $0.604$ & $0.603$ \\
\bottomrule
\end{tabular}
\end{threeparttable}
\end{table}

\begin{table}[htbp]
\centering
\caption{Root mean squared error (RMSE) of the estimated
difference in restricted mean survival time (dRMST)
in the simulation study
(Scenario $2$: delayed treatment effect)}
\label{tab:sim_s2_rmse}
\begin{threeparttable}
\small
\setlength{\tabcolsep}{5pt}
\begin{tabular}{@{}rrccccc@{}}
\toprule
\multirow{2}{*}{$n$} & \multirow{2}{*}{$p$}
& \multicolumn{2}{c}{GEE} & \multirow{2}{*}{\shortstack{Bayesian\\GMM}}
& \multicolumn{2}{c}{Proposed} \\
\cmidrule(lr){3-4}\cmidrule(lr){6-7}
& & Huber--White & HC3 & & Uncorrected & df-corrected \\
\midrule
$30$ & $0$ & $1.379$ & $1.379$ & $1.350$ & $1.354$ & $1.350$ \\
 & $1$ & $1.369$ & $1.369$ & $1.364$ & $1.351$ & $1.347$ \\
 & $2$ & $1.359$ & $1.359$ & $1.339$ & $1.346$ & $1.342$ \\
 & $3$ & $1.347$ & $1.347$ & $1.072$ & $1.338$ & $1.334$ \\
\midrule
$50$ & $0$ & $1.056$ & $1.056$ & $1.044$ & $1.045$ & $1.044$ \\
 & $1$ & $1.040$ & $1.040$ & $1.041$ & $1.032$ & $1.031$ \\
 & $2$ & $1.022$ & $1.022$ & $1.118$ & $1.016$ & $1.016$ \\
 & $3$ & $1.001$ & $1.001$ & $1.363$ & $0.998$ & $0.997$ \\
\midrule
$70$ & $0$ & $0.892$ & $0.892$ & $0.885$ & $0.885$ & $0.885$ \\
 & $1$ & $0.876$ & $0.876$ & $0.873$ & $0.871$ & $0.870$ \\
 & $2$ & $0.858$ & $0.858$ & $0.871$ & $0.855$ & $0.855$ \\
 & $3$ & $0.840$ & $0.840$ & $1.050$ & $0.838$ & $0.837$ \\
\midrule
$100$ & $0$ & $0.745$ & $0.745$ & $0.741$ & $0.741$ & $0.741$ \\
 & $1$ & $0.729$ & $0.729$ & $0.727$ & $0.726$ & $0.726$ \\
 & $2$ & $0.711$ & $0.711$ & $0.711$ & $0.709$ & $0.709$ \\
 & $3$ & $0.692$ & $0.692$ & $0.713$ & $0.691$ & $0.691$ \\
\midrule
$150$ & $0$ & $0.611$ & $0.611$ & $0.608$ & $0.608$ & $0.608$ \\
 & $1$ & $0.596$ & $0.596$ & $0.594$ & $0.594$ & $0.594$ \\
 & $2$ & $0.580$ & $0.580$ & $0.580$ & $0.579$ & $0.579$ \\
 & $3$ & $0.564$ & $0.564$ & $0.570$ & $0.563$ & $0.563$ \\
\bottomrule
\end{tabular}
\end{threeparttable}
\end{table}

\begin{table}[htbp]
\centering
\caption{Coverage probabilities (\%) of $95\%$ confidence
and credible intervals for the difference in restricted
mean survival time (dRMST) in the simulation study
(Scenario $1$: early treatment effect)}
\label{tab:sim_s1_coverage}
\begin{threeparttable}
\small
\setlength{\tabcolsep}{5pt}
\begin{tabular}{@{}rrccccc@{}}
\toprule
\multirow{2}{*}{$n$} & \multirow{2}{*}{$p$}
& \multicolumn{2}{c}{GEE} & \multirow{2}{*}{\shortstack{Bayesian\\GMM}}
& \multicolumn{2}{c}{Proposed} \\
\cmidrule(lr){3-4}\cmidrule(lr){6-7}
& & Huber--White & HC3 & & Uncorrected & df-corrected \\
\midrule
$30$ & $0$ & $93.1$ & $94.7$ & $95.3$ & $93.4$ & $95.0$ \\
 & $1$ & $92.4$ & $94.9$ & $99.9$ & $92.8$ & $95.0$ \\
 & $2$ & $91.8$ & $95.2$ & $100.0$ & $92.7$ & $95.3$ \\
 & $3$ & $91.0$ & $95.4$ & $100.0$ & $92.9$ & $95.9$ \\
\midrule
$50$ & $0$ & $93.9$ & $94.9$ & $95.1$ & $94.0$ & $95.0$ \\
 & $1$ & $93.6$ & $95.0$ & $97.2$ & $93.7$ & $94.9$ \\
 & $2$ & $93.2$ & $95.1$ & $99.9$ & $93.6$ & $95.2$ \\
 & $3$ & $92.8$ & $95.3$ & $100.0$ & $93.6$ & $95.5$ \\
\midrule
$70$ & $0$ & $94.2$ & $94.9$ & $95.1$ & $94.3$ & $95.0$ \\
 & $1$ & $94.1$ & $95.2$ & $95.9$ & $94.2$ & $95.1$ \\
 & $2$ & $93.9$ & $95.2$ & $97.8$ & $94.2$ & $95.3$ \\
 & $3$ & $93.7$ & $95.4$ & $99.9$ & $94.3$ & $95.5$ \\
\midrule
$100$ & $0$ & $94.4$ & $94.9$ & $95.0$ & $94.4$ & $94.9$ \\
 & $1$ & $94.2$ & $94.9$ & $95.3$ & $94.3$ & $94.9$ \\
 & $2$ & $94.1$ & $95.0$ & $95.8$ & $94.3$ & $95.0$ \\
 & $3$ & $94.0$ & $95.1$ & $97.0$ & $94.4$ & $95.2$ \\
\midrule
$150$ & $0$ & $94.7$ & $95.0$ & $95.0$ & $94.7$ & $95.0$ \\
 & $1$ & $94.6$ & $95.0$ & $95.2$ & $94.6$ & $95.0$ \\
 & $2$ & $94.6$ & $95.2$ & $95.6$ & $94.7$ & $95.1$ \\
 & $3$ & $94.5$ & $95.2$ & $95.9$ & $94.7$ & $95.2$ \\
\bottomrule
\end{tabular}
\end{threeparttable}
\end{table}

\begin{table}[htbp]
\centering
\caption{Coverage probabilities (\%) of $95\%$ confidence
and credible intervals for the difference in restricted
mean survival time (dRMST) in the simulation study
(Scenario $2$: delayed treatment effect)}
\label{tab:sim_s2_coverage}
\begin{threeparttable}
\small
\setlength{\tabcolsep}{5pt}
\begin{tabular}{@{}rrccccc@{}}
\toprule
\multirow{2}{*}{$n$} & \multirow{2}{*}{$p$}
& \multicolumn{2}{c}{GEE} & \multirow{2}{*}{\shortstack{Bayesian\\GMM}}
& \multicolumn{2}{c}{Proposed} \\
\cmidrule(lr){3-4}\cmidrule(lr){6-7}
& & Huber--White & HC3 & & Uncorrected & df-corrected \\
\midrule
$30$ & $0$ & $93.3$ & $94.9$ & $95.5$ & $93.5$ & $95.2$ \\
 & $1$ & $92.7$ & $95.1$ & $99.9$ & $93.0$ & $95.2$ \\
 & $2$ & $91.9$ & $95.3$ & $100.0$ & $93.0$ & $95.6$ \\
 & $3$ & $91.2$ & $95.6$ & $100.0$ & $93.2$ & $96.2$ \\
\midrule
$50$ & $0$ & $94.2$ & $95.1$ & $95.3$ & $94.2$ & $95.2$ \\
 & $1$ & $93.9$ & $95.3$ & $97.5$ & $94.0$ & $95.3$ \\
 & $2$ & $93.5$ & $95.4$ & $99.9$ & $94.0$ & $95.4$ \\
 & $3$ & $93.2$ & $95.6$ & $100.0$ & $94.1$ & $95.8$ \\
\midrule
$70$ & $0$ & $94.3$ & $94.9$ & $95.1$ & $94.3$ & $95.0$ \\
 & $1$ & $94.1$ & $95.1$ & $96.0$ & $94.2$ & $95.0$ \\
 & $2$ & $93.8$ & $95.2$ & $97.9$ & $94.1$ & $95.1$ \\
 & $3$ & $93.6$ & $95.3$ & $99.9$ & $94.2$ & $95.4$ \\
\midrule
$100$ & $0$ & $94.6$ & $95.0$ & $95.1$ & $94.6$ & $95.1$ \\
 & $1$ & $94.5$ & $95.2$ & $95.5$ & $94.5$ & $95.1$ \\
 & $2$ & $94.3$ & $95.3$ & $96.1$ & $94.5$ & $95.2$ \\
 & $3$ & $94.3$ & $95.4$ & $97.2$ & $94.6$ & $95.5$ \\
\midrule
$150$ & $0$ & $94.7$ & $95.0$ & $95.0$ & $94.6$ & $95.0$ \\
 & $1$ & $94.6$ & $95.1$ & $95.3$ & $94.6$ & $95.0$ \\
 & $2$ & $94.5$ & $95.1$ & $95.5$ & $94.6$ & $95.1$ \\
 & $3$ & $94.4$ & $95.2$ & $95.8$ & $94.7$ & $95.2$ \\
\bottomrule
\end{tabular}
\end{threeparttable}
\end{table}

\begin{table}[htbp]
\centering
\caption{Average widths of $95\%$ confidence and credible
intervals for the difference in restricted mean survival
time (dRMST) in the simulation study
(Scenario $1$: early treatment effect)}
\label{tab:sim_s1_width}
\begin{threeparttable}
\small
\setlength{\tabcolsep}{5pt}
\begin{tabular}{@{}rrccccc@{}}
\toprule
\multirow{2}{*}{$n$} & \multirow{2}{*}{$p$}
& \multicolumn{2}{c}{GEE} & \multirow{2}{*}{\shortstack{Bayesian\\GMM}}
& \multicolumn{2}{c}{Proposed} \\
\cmidrule(lr){3-4}\cmidrule(lr){6-7}
& & Huber--White & HC3 & & Uncorrected & df-corrected \\
\midrule
$30$ & $0$ & $5.576$ & $5.974$ & $5.985$ & $5.518$ & $5.923$ \\
 & $1$ & $5.430$ & $6.043$ & $16.332$ & $5.453$ & $5.976$ \\
 & $2$ & $5.278$ & $6.113$ & $30.685$ & $5.456$ & $6.120$ \\
 & $3$ & $5.119$ & $6.182$ & $34.514$ & $5.488$ & $6.314$ \\
\midrule
$50$ & $0$ & $4.363$ & $4.544$ & $4.531$ & $4.328$ & $4.510$ \\
 & $1$ & $4.249$ & $4.520$ & $5.854$ & $4.246$ & $4.475$ \\
 & $2$ & $4.130$ & $4.490$ & $17.110$ & $4.191$ & $4.475$ \\
 & $3$ & $4.009$ & $4.456$ & $31.214$ & $4.148$ & $4.490$ \\
\midrule
$70$ & $0$ & $3.702$ & $3.811$ & $3.799$ & $3.678$ & $3.787$ \\
 & $1$ & $3.605$ & $3.765$ & $3.956$ & $3.598$ & $3.734$ \\
 & $2$ & $3.504$ & $3.715$ & $5.602$ & $3.534$ & $3.699$ \\
 & $3$ & $3.401$ & $3.660$ & $16.692$ & $3.475$ & $3.670$ \\
\midrule
$100$ & $0$ & $3.106$ & $3.170$ & $3.161$ & $3.091$ & $3.154$ \\
 & $1$ & $3.025$ & $3.117$ & $3.166$ & $3.018$ & $3.096$ \\
 & $2$ & $2.941$ & $3.061$ & $3.216$ & $2.954$ & $3.048$ \\
 & $3$ & $2.854$ & $3.001$ & $3.680$ & $2.892$ & $3.001$ \\
\midrule
$150$ & $0$ & $2.542$ & $2.577$ & $2.571$ & $2.533$ & $2.567$ \\
 & $1$ & $2.475$ & $2.525$ & $2.544$ & $2.470$ & $2.512$ \\
 & $2$ & $2.406$ & $2.470$ & $2.518$ & $2.412$ & $2.461$ \\
 & $3$ & $2.334$ & $2.413$ & $2.496$ & $2.353$ & $2.410$ \\
\bottomrule
\end{tabular}
\end{threeparttable}
\end{table}

\begin{table}[htbp]
\centering
\caption{Average widths of $95\%$ confidence and credible
intervals for the difference in restricted mean survival
time (dRMST) in the simulation study
(Scenario $2$: delayed treatment effect)}
\label{tab:sim_s2_width}
\begin{threeparttable}
\small
\setlength{\tabcolsep}{5pt}
\begin{tabular}{@{}rrccccc@{}}
\toprule
\multirow{2}{*}{$n$} & \multirow{2}{*}{$p$}
& \multicolumn{2}{c}{GEE} & \multirow{2}{*}{\shortstack{Bayesian\\GMM}}
& \multicolumn{2}{c}{Proposed} \\
\cmidrule(lr){3-4}\cmidrule(lr){6-7}
& & Huber--White & HC3 & & Uncorrected & df-corrected \\
\midrule
$30$ & $0$ & $5.234$ & $5.608$ & $5.630$ & $5.187$ & $5.569$ \\
 & $1$ & $5.090$ & $5.667$ & $16.932$ & $5.122$ & $5.614$ \\
 & $2$ & $4.941$ & $5.725$ & $31.169$ & $5.118$ & $5.745$ \\
 & $3$ & $4.787$ & $5.784$ & $34.667$ & $5.143$ & $5.922$ \\
\midrule
$50$ & $0$ & $4.087$ & $4.257$ & $4.250$ & $4.058$ & $4.229$ \\
 & $1$ & $3.976$ & $4.230$ & $5.697$ & $3.977$ & $4.193$ \\
 & $2$ & $3.863$ & $4.201$ & $17.958$ & $3.925$ & $4.191$ \\
 & $3$ & $3.745$ & $4.165$ & $31.785$ & $3.881$ & $4.202$ \\
\midrule
$70$ & $0$ & $3.465$ & $3.567$ & $3.558$ & $3.445$ & $3.547$ \\
 & $1$ & $3.371$ & $3.521$ & $3.719$ & $3.367$ & $3.494$ \\
 & $2$ & $3.274$ & $3.471$ & $5.568$ & $3.304$ & $3.458$ \\
 & $3$ & $3.173$ & $3.416$ & $17.735$ & $3.246$ & $3.429$ \\
\midrule
$100$ & $0$ & $2.906$ & $2.965$ & $2.959$ & $2.893$ & $2.952$ \\
 & $1$ & $2.827$ & $2.913$ & $2.960$ & $2.822$ & $2.896$ \\
 & $2$ & $2.745$ & $2.858$ & $3.015$ & $2.760$ & $2.847$ \\
 & $3$ & $2.661$ & $2.799$ & $3.517$ & $2.698$ & $2.801$ \\
\midrule
$150$ & $0$ & $2.378$ & $2.411$ & $2.406$ & $2.371$ & $2.403$ \\
 & $1$ & $2.314$ & $2.360$ & $2.379$ & $2.310$ & $2.350$ \\
 & $2$ & $2.247$ & $2.307$ & $2.352$ & $2.253$ & $2.300$ \\
 & $3$ & $2.177$ & $2.251$ & $2.328$ & $2.196$ & $2.250$ \\
\bottomrule
\end{tabular}
\end{threeparttable}
\end{table}

\clearpage

\section{Additional figures and tables of the clinical trial data}
\begin{figure}[htbp]
    \centering
    \includegraphics[width=0.95\textwidth]{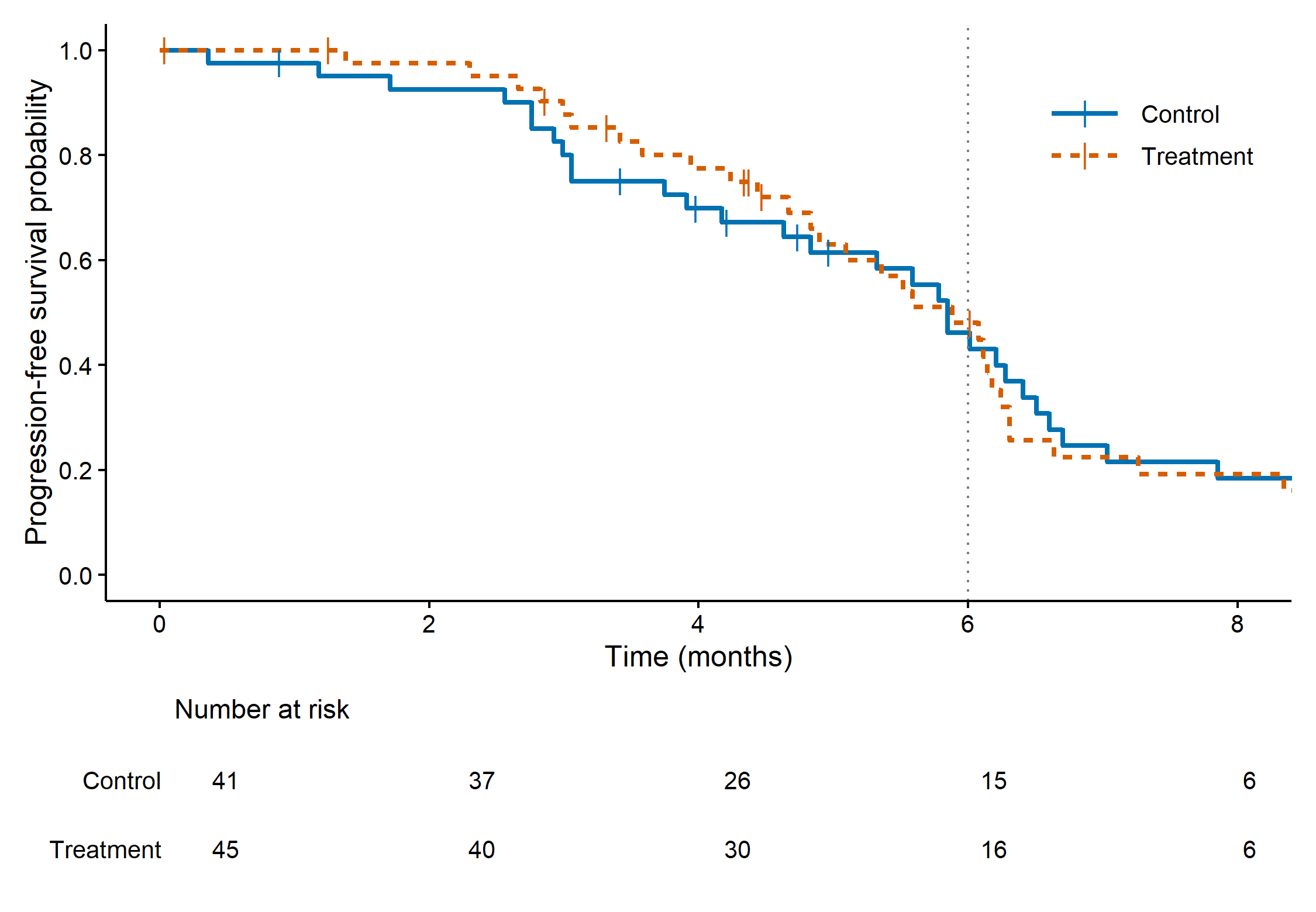}
    \caption{
        Kaplan--Meier curves for progression-free survival
        in the treatment and control arms.
        The analysis includes 86 patients
        (45 in the treatment arm and 41 in the control arm).
        The vertical dotted line indicates $\tau=6$ months,
        the restriction time used for RMST estimation.
        Vertical tick marks indicate censored observations.
        The numbers at risk are shown below the curves.
    }
    \label{fig:km_pfs}
\end{figure}

\begin{table}[htbp]
\centering
\caption{Baseline characteristics of patients included in the analysis}
\label{tab:baseline}
\begin{threeparttable}
\small
\begin{tabular}{@{}lccc@{}}
\toprule
Characteristic
& Overall ($N=86$)
& Treatment ($N=45$)
& Control ($N=41$) \\
\midrule

ECOG PS, $n$ (\%) & & & \\
\quad $0$ & $29$ ($33.7\%$) & $14$ ($31.1\%$) & $15$ ($36.6\%$) \\
\quad $1$ & $52$ ($60.5\%$) & $28$ ($62.2\%$) & $24$ ($58.5\%$) \\
\quad $2$ & $5$ ($5.8\%$) & $3$ ($6.7\%$) & $2$ ($4.9\%$) \\
\addlinespace

Sex, $n$ (\%) & & & \\
\quad Male & $37$ ($43.0\%$) & $21$ ($46.7\%$) & $16$ ($39.0\%$) \\
\quad Female & $49$ ($57.0\%$) & $24$ ($53.3\%$) & $25$ ($61.0\%$) \\
\addlinespace

Age (years), mean (SD)
    & $65.06$ ($8.71$)
    & $63.54$ ($9.13$)
    & $66.72$ ($8.00$) \\

\bottomrule
\end{tabular}

\begin{tablenotes}[flushleft]
\footnotesize
\item \textit{Note:}
ECOG PS denotes Eastern Cooperative Oncology Group
performance status; SD denotes standard deviation.
\end{tablenotes}
\end{threeparttable}
\end{table}

\begin{figure}[htbp]
\centering

\begin{subfigure}{0.85\textwidth}
    \centering
    \includegraphics[width=\linewidth]{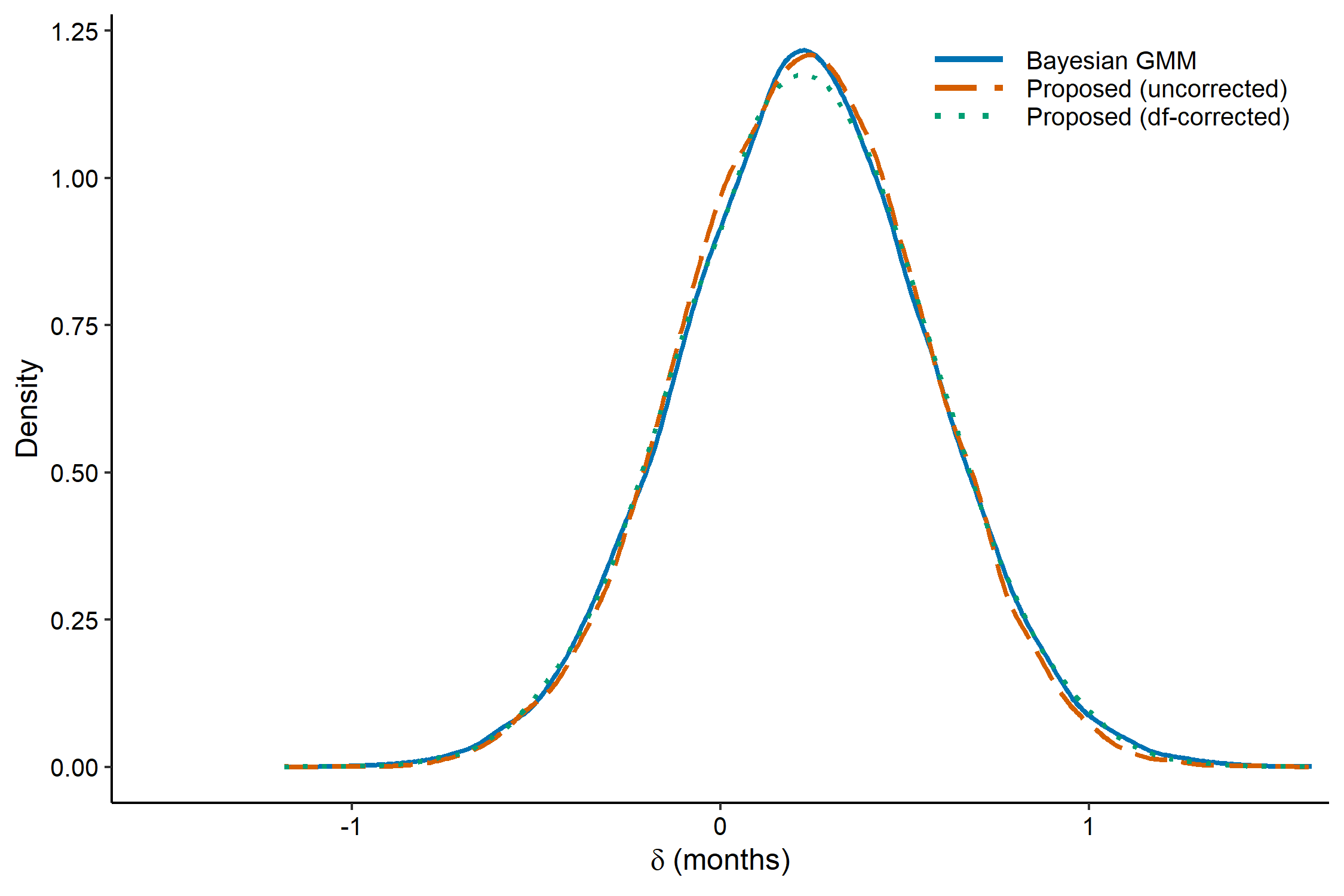}
    \caption{Unadjusted analysis}
    \label{fig:posterior_unadjust}
\end{subfigure}

\vspace{0.4cm}

\begin{subfigure}{0.85\textwidth}
    \centering
    \includegraphics[width=\linewidth]{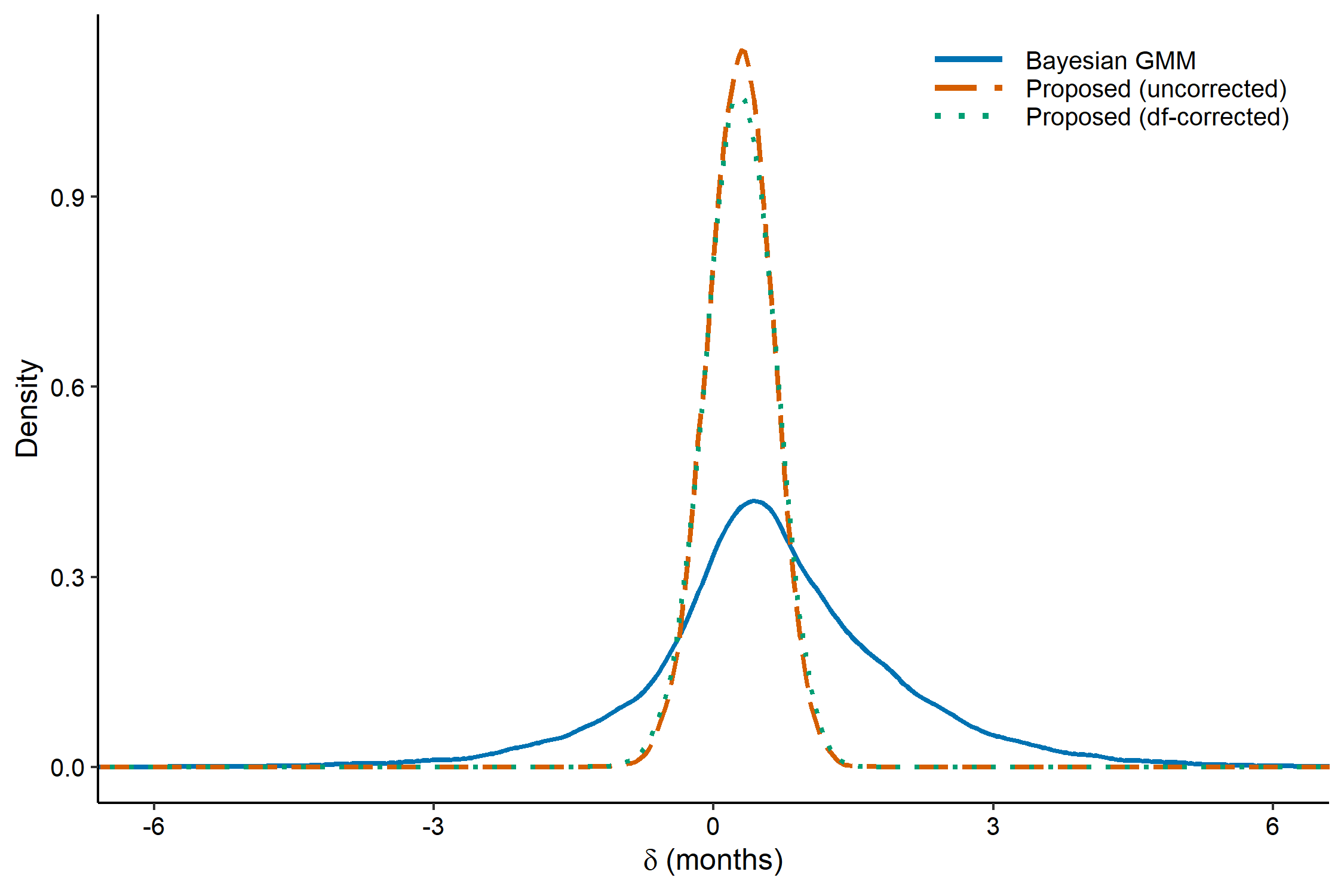}
    \caption{Covariate-adjusted analysis}
    \label{fig:posterior_adjust}
\end{subfigure}

\caption{
Generalized posterior densities of the difference
in RMST at $\tau=6$ months obtained using
Bayesian GMM and the uncorrected and df-corrected proposed methods.
(a) Unadjusted analysis.
(b) Analysis adjusted for baseline ECOG performance
status, sex, and age.
The densities are estimated from MCMC samples
using kernel density estimation.
Note that the horizontal axis scales differ between panels.
}
\label{fig:posterior_density}
\end{figure}

\clearpage


\end{document}